\documentclass[fleqn,10pt]{SelfArx} 

\definecolor{color1}{RGB}{0,0,90} 
\definecolor{color2}{RGB}{0,20,20} 

\usepackage{tikz}
\usetikzlibrary{arrows.meta,positioning}

\usepackage{array}
\usepackage{multirow}
\PassOptionsToPackage{hyphens}{url}
\usepackage{hyperref} 
\hypersetup{hidelinks,colorlinks,breaklinks=true,urlcolor=color2,citecolor=color1,linkcolor=color1,bookmarksopen=false,pdftitle={SWORD: Word-Level Fusion of Enhancement Variants for Noise-Robust Semantic Speech Transmission},pdfauthor={Omer Guz, Michael Fire, Sharon Gannot}}

\newcommand{\PlannedFloat}[3]{%
  \IfFileExists{#2.tex}{\input{#2}}{%
    \begin{#1}[!t]\centering
    \fbox{\parbox{0.9\linewidth}{\centering\small Placeholder for \texttt{\detokenize{#2}.tex}}}
    \caption{Placeholder.}\label{#3}
    \end{#1}}}

\newcommand{\OneLineLonger}{\looseness=1\relax}
\newcommand{\OneLineShorter}{\looseness=-1\relax}

\JournalInfo{\mbox{}}
\Archive{}

\PaperTitle{SWORD: Word-Level Fusion of Enhancement Variants for Noise-Robust Semantic Speech Transmission}

\Authors{Omer Guz\textsuperscript{1}*, Sharon Gannot\textsuperscript{2}, Michael Fire\textsuperscript{1}}
\affiliation{\textsuperscript{1}\textit{Faculty of Computer and Information Science, Ben-Gurion University of the Negev, Beer-Sheva, Israel}}
\affiliation{\textsuperscript{2}\textit{Faculty of Engineering, Bar-Ilan University, Ramat Gan, Israel}}
\affiliation{*Corresponding author. \textbf{E-mail addresses}: guzo@post.bgu.ac.il (Omer Guz), mickyfi@bgu.ac.il (Michael Fire), Sharon.Gannot@biu.ac.il (Sharon Gannot)}

\newcommand{\keywordname}{Keywords}

\Abstract{Semantic speech communication sends a transcript and a short description of the speaker's voice instead of the sound, which
needs much less bandwidth than compressed audio. In noise, however, the recognizer mishears words, and the listener hears a
fluent sentence with wrong words. We present SWORD, which makes this transcript more accurate without retraining the
recognizer. SWORD transcribes the recording and several enhanced versions of it with the same recognizer. Wherever the
transcripts disagree, a small learned model picks the word best supported by the versions and the audio. We tested SWORD on
about 22.5 hours of English read speech (10,929 recordings), from clean audio to severe noise of nine types, including unseen
speakers, at four recognizer sizes. With the second-smallest recognizer, SWORD's word error rate is 1.8 to 4.0 percentage
points below that of beam search, and 3.2 to 12.0 points below it in severe noise. It also outperforms a recent
enhancement-based method and a learned system-combination method. At no recognizer size and in no noise range is SWORD
significantly worse than the recognizer's standard decodings, and its gain is largest in severe noise and with smaller
recognizers. SWORD sends about 370 bytes per recording, 4 to 33 times fewer than two audio codecs, in exchange for longer
processing at the sender. Potential applications include voice communication over satellite links, congested cellular
networks, and field radios. The code will be released as open source upon acceptance.
}

\begin{document}

\flushbottom 

\maketitle 

\thispagestyle{empty} 


\section{Introduction} 

\label{sec:intro}
\suppressfloats[t]%

\PlannedFloat{figure*}{figures/fig_overview}{fig:overview}

\setlength{\emergencystretch}{1.5em}%
Sending voice over a network costs bandwidth, and many communication channels (links) have little
of it to spare: satellite uplinks, congested cellular networks, battery-powered
field radios. On such links, the codec, the software that compresses speech
for transmission, sets the cost of carrying speech. Codecs
such as Opus~\cite{valin2012opus} and EnCodec~\cite{defossez2023encodec}
operate at kilobits per second (kbps): Opus from $6$~kbps upward, and EnCodec at $1.5$ to $24$~kbps. Semantic speech communication is a recent alternative that cuts
this cost by an order of
magnitude~\cite{wang2025stcts}. Instead of compressing the sound, the
sender runs automatic speech recognition (ASR), software that converts
speech to text, and transmits the transcript together with a speaker
embedding, a small numeric ``fingerprint'' of the speaker's voice. At the
far end, a text-to-speech (TTS) model speaks the transcript back in the
original voice~\cite{weng2023deepscst}. The transcript, however, is
only as reliable as the recognizer that produced it: a misheard word
reaches the listener as if it were real, and noise in the recording makes this worse.

Recent systems improved the approach by protecting the transmitted description against channel
errors, lowering the bitrate, and improving the reconstructed
voice~\cite{wang2025stcts,weng2023deepscst,weng2021deepsc,xiao2022dsst,yao2024nst,zeybek2025hybrid}.
Text-based systems take the sender's transcript as given.

Two gaps follow. First, robustness is tested against the wrong noise. These
systems are evaluated against noise and fading on the radio
link~\cite{weng2023deepscst,weng2021deepsc,xiao2022dsst,yao2024nst},
not against acoustic noise: the traffic, wind, and background
talkers that enter the microphone with the speech. Second, and more seriously, the semantic path
fails in a way a codec does not. When the recognizer mishears under noise,
the receiver hears a fluent, cleanly synthesized sentence with words that
were not spoken. Koenecke et al.~\cite{koenecke2024careless} documented
transcripts of the Whisper recognizer with entire phrases or sentences that were not in the audio. The usual answer
is to clean the recording before it is recognized.

The obvious countermeasure often backfires. Placing a speech enhancer, a
denoiser, ahead of the recognizer frequently raises the error rate instead
of lowering it. The distortions the enhancer itself introduces,
known as processing artifacts, can mislead the recognizer more than the noise it
removes~\cite{iwamoto2022artifacts,ochiai2024rethinking,chondhekar2025denoising}.

An enhancer, however, does not change every word in the same way. The
enhanced versions of one recording can lead the same recognizer to
different errors, so a word lost in one version can be correct in another.

In this study, we present SWORD (Selection of WORDs across enhancement variants), a sender that turns this disagreement between
enhanced versions into a way of correcting the transcript (Figure~\ref{fig:overview}). SWORD works in three stages. First, it
makes five versions of the recording, which we call enhancement variants: the recording itself and four enhanced versions from two
different enhancers, one of them mixed back with the recording at three weights. It transcribes all five with the same
recognizer. Second, it lines the five transcripts up word by word, so that, at every position of the sentence, it sees which
words the versions propose. Third, wherever the versions disagree, a small model called the selector picks one word. The
selector was trained beforehand on recordings whose correct transcripts are known. It bases the choice on how many versions
propose each word, how confident the recognizer was in each version, and how well the audio of each version supports the word.
The chosen words form the transmitted transcript. The recognizer, the enhancers, and the receiver can each be replaced.

SWORD is inspired by two earlier ideas. ROVER~\cite{fiscus1997rover} lines up the transcripts of several recognizers and
keeps, at every word position, the word with the most votes. Kumar et al.~\cite{kumar2014fusion} applied the same vote to the transcripts
of several enhanced versions of one recording. SWORD keeps this second setting, but replaces the vote with
a learned decision, an idea that iROVER~\cite{hillard2007irover} applied to the outputs of different recognizers.
Conf-OA~\cite{li2026oa}, a recent method that we compare with, also uses enhancement. For each recording, it chooses how much of
the enhanced signal to mix with the original and keeps one transcript, whereas SWORD keeps all the versions and chooses word by
word. Section~\ref{sec:related} explains these methods in more detail.

We tested SWORD on $10{,}929$ recordings of English read speech from the public LibriSpeech
corpus~\cite{panayotov2015librispeech}. We added two kinds of noise, computer-generated white noise and one competing talker
from the MUSAN corpus~\cite{snyder2015musan}, at six levels from mild ($30$~dB signal-to-noise ratio, SNR) to severe ($0$~dB),
and also tested each sentence without noise. The selector was trained on $7{,}800$ other recordings, and the test
recordings form four sets. In-domain A and In-domain B hold new sentences of the training speakers ($1{,}948$ and
$2{,}597$ recordings). The speaker-disjoint set holds $3{,}900$ recordings of $33$ speakers absent from training,
and the external noise set holds $2{,}484$ recordings with seven types of real recorded noise.
We ran SWORD with four
sizes of the Whisper recognizer, from $39$ to $809$ million parameters: three described by Radford
et al.~\cite{radford2023whisper} and the later Whisper-large-v3-turbo.
We compared it with the recognizer's two standard decodings, its built-in ways of producing a transcript: greedy decoding,
which keeps the most probable word piece at each step, and beam search, which keeps several candidate transcripts
(Section~\ref{sec:setup:instantiation}). We also compared it with a vote over the same transcripts (ROVER), with
Conf-OA, and with methods that keep one whole transcript per recording. Finally, we compared the number of bytes it sends with
that of two audio codecs, each at two bitrates.

We measure accuracy by the word error rate (WER), the share of the spoken words that the transcript gets wrong. With the
Whisper-base recognizer, SWORD's WER is $2.9$ to $6.2$ percentage points lower than that of our implementation of Conf-OA on In-domain A,
In-domain B, and the speaker-disjoint set, and $4.8$ to $16.1$ points lower in the noisiest conditions
(\mbox{$0$ to $5$~dB}). It is $1.8$ to $4.0$ points lower than that of beam search, the stronger of the two standard
decodings, on all four test sets, and in clean audio it is never significantly worse than either standard decoding.
SWORD's advantage over beam search shrinks as the recognizer grows, to between $0.2$ and $0.7$ points for the largest,
Whisper-large-v3-turbo (significant on two of the three test sets). Section~\ref{sec:results} reports the full results,
including the payload against audio codecs and the contribution of each part of SWORD.

Upon acceptance of this paper, we will release the complete system as open-source code: SWORD, the main compared methods (greedy decoding, beam search, ROVER, and
Conf-OA), and the scoring. We will also release the lists of recordings, noise files, and random seeds from which every test
recording can be recreated from public corpora. Together, they form a benchmark for semantic speech senders under acoustic
noise; to the best of our knowledge, no earlier semantic speech transmission system has been evaluated under controlled acoustic
noise over a range of acoustic SNRs (Weng et al.~\cite{weng2024robust} vary the SNR of the wireless channel).

The rest of the paper is organized as follows. Section~\ref{sec:related} reviews semantic speech transmission, speech
enhancement for recognition, the methods that combine several transcripts, including those that SWORD builds on, and decoding, N-best
reranking, and generative error correction. Section~\ref{sec:methods} describes SWORD, and Section~\ref{sec:setup} the data, the
compared systems, and the measures. Section~\ref{sec:results} reports the results: accuracy over all conditions, accuracy by audio quality, payload against
audio codecs, the contribution of each part of SWORD, the effect of recognizer size, and the processing time.
Section~\ref{sec:discussion} discusses where SWORD helps, its less favorable results, and its limitations, and Section~\ref{sec:conclusion}
concludes.

\section{Related Work}
\label{sec:related}
\suppressfloats[t]%
This section reviews semantic speech transmission (Section~\ref{sec:related:semantic}), speech enhancement for
recognition (Section~\ref{sec:related:enhancement}), the combination of recognition hypotheses
(Section~\ref{sec:related:combination}), and decoding, N-best reranking, and generative error correction (Section~\ref{sec:related:reranking}).

\subsection{Semantic Speech Transmission}
\label{sec:related:semantic}

Semantic speech transmission replaces the transmitted waveform with a compact
description of it, trading reconstruction fidelity for bandwidth.
The idea of sending speech as recognized units, from which the receiver synthesizes speech, is older than deep learning. In
$1989$, Picone and Doddington~\cite{picone1989phonetic} coded speech at $100$ to $400$~bits per second as a sequence of phonetic
units recognized at the sender.
In $1998$, Tokuda et al.~\cite{tokuda1998vlbr} built a coder that recognizes speech with hidden Markov models (HMMs) at the
sender and synthesizes it from HMMs at the receiver. In $2001$, Lee and Cox~\cite{lee2001vlbr} built a very low-bitrate coder
on the same recognition and synthesis paradigm, using the speech units of a text-to-speech system. In $2018$, Kleijn et
al.~\cite{kleijn2018wavenet} used a WaveNet generative model to synthesize high-quality speech from the bit stream of a
parametric coder at $2.4$~kbps.
In $2021$, Xie et al.~\cite{xie2021deepsc} introduced DeepSC, a deep-learning semantic
communication system for text, and Weng and Qin~\cite{weng2021deepsc} trained DeepSC-S, a jointly designed transmitter and
receiver that learn speech features and protect them against the distortion of simulated radio channels.
The 2023 follow-up, DeepSC-ST~\cite{weng2023deepscst}, transmits
recognition-related text features: the receiver recovers the text from them and
synthesizes a waveform from that text and speaker information registered in advance.

Other systems adapted the rate frame by frame: DSST~\cite{xiao2022dsst}, in $2023$, from the estimated entropy of each frame,
and NST~\cite{yao2024nst}, in $2024$, under an objective that balances rate against fidelity and perceived quality.
In $2025$,
STCTS~\cite{wang2025stcts} reached about $80$~bits per
second by splitting the signal into separate text, prosody (rhythm and
melody), and speaker-timbre streams. These systems
evaluate robustness primarily against the communication channel; the
microphone signal is taken as given.

In $2025$, Weng et al.~\cite{weng2024robust} considered corrupted input speech. In $2026$, Song
et al.~\cite{song2026stabletoken} showed that the semantic tokens with which speech language models represent speech change under
acoustic noise even when the speech stays intelligible, and trained a more stable tokenizer.

\subsection{Speech Enhancement for Recognition}
\label{sec:related:enhancement}

A speech enhancer, or denoiser, removes noise from a recording before a recognizer transcribes it, and studies disagree on
whether this helps recognition. Iwamoto et
al.~\cite{iwamoto2022artifacts} decomposed an enhancer's output error into
two terms: residual noise, the noise the enhancer failed to remove, and the
processing artifacts it introduced on its own. They found that recognition
degradation is driven mainly by the artifact term, not by the
residual noise. Mixing a share of the raw input back into the
enhanced signal (observation adding) weakens the artifacts enough to
reverse the sign of the accuracy change.

A fixed mixing weight need not help, however. Araki et
al.~\cite{araki2023residual} wrote observation adding as an explicit
interpolation between the observed and enhanced signals; in their
recorded-babble experiment, the equal-weight ($0.5/0.5$) setting increased the ASR
WER relative to the enhanced signal.
Ochiai et al.~\cite{ochiai2024rethinking} extended the decomposition with a third
term, residual interference, and showed that reducing the artifact term improves
recognition.

Li et al.~\cite{li2026oa} proposed Conf-OA, which chooses the mixing weight of observation adding separately for every
recording. It first recognizes both the observed recording and its enhanced version, and measures how confident the
recognizer is in each transcript. It then mixes the two signals with weights proportional to these two confidences, so that
the signal the recognizer trusts more counts more, and recognizes the mixture; this last transcript is the output. Conf-OA
thus adapts the enhancement to each recording, but it still produces one signal and one transcript.

Whether enhancement helps also depends on the recognizer behind it, as much
as on the enhancer itself.
Whisper~\cite{radford2023whisper}, the recognizer of this study, is a family of open speech recognizers whose first models were
trained on $680{,}000$ hours of transcribed web audio and released in sizes from $39$ million to $1.55$ billion parameters.
Trabelsi et al.~\cite{trabelsi2024isnoise} ran the same noise-reduction
front-ends across Whisper models of different sizes, and the front-ends helped the
smaller models while degrading Whisper-large on identical
audio. The training data of Whisper already cover many
environments~\cite{radford2023whisper}, whereas the artifacts of an
independently trained enhancer fall outside them.
In medical transcription, Chondhekar et al.~\cite{chondhekar2025denoising} found that an enhancer trained for perceptual
quality~\cite{fu2021metricgan} raised the semantic word error rate of their study in all forty configurations, by $1.1$ to $46.6$ points.

Bagchi et al.~\cite{bagchi2018mimic}
trained an enhancer with a mimic loss: an acoustic classifier trained on
clean speech should give the same outputs for the enhanced speech as for the
clean speech.
TF-GridNet~\cite{wang2023tfgridnet} models
time and frequency jointly, at both full-band and sub-band resolution.

Prior work has also made the enhancement decision input-dependent. Sato et
al.~\cite{sato2021switching} switched the ASR input between observed and
enhanced speech using estimates of the interference and noise levels, and later learned this choice
directly, including soft switching through a weighted mixture of the two
signals~\cite{sato2022learning}.

\subsection{Combining Recognition Hypotheses}
\label{sec:related:combination}

Combining several recognition hypotheses of the same speech is a long-standing
way to lower the error rate. In 1997, Fiscus~\cite{fiscus1997rover} introduced
ROVER (Recognizer Output Voting Error Reduction), which aligns the outputs of several recognizers word by word into a word
transition network. Each position of the network holds the words that the recognizers propose, and ROVER takes a vote at every
position. In 2000, Mangu et
al.~\cite{mangu2000consensus} built a similar structure, the confusion
network, from the word lattice of a single recognizer, the graph of its
candidate transcripts, and picked at each position the word with the highest posterior probability (consensus decoding).

Later work replaced the vote with a learned decision. In 2007, Hillard et
al.~\cite{hillard2007irover} proposed iROVER, in which a classifier trained on
lattice features chooses, at each position of the ROVER alignment, the system
most likely to be correct, with a lower WER than ROVER on TC-STAR English.
Hoffmeister et al.~\cite{hoffmeister2008icnc} carried this classifier over to the combination of confusion networks, where it
chooses among the competing words at each position of the network.

A vote has also been taken across enhancement front-ends instead of
recognizers. In 2014, Kumar et
al.~\cite{kumar2014fusion} applied ROVER to the transcripts obtained with four
front-ends (the unprocessed signal and three denoising methods, among them
Wiener filtering and spectral subtraction) behind a recognizer trained on
clean speech; they also fused several
parameter settings of one denoising method. On every Aurora4 test set that
they report, the vote had a lower WER than the best single front-end.

SWORD builds on these methods: it keeps the setting of Kumar et al.~\cite{kumar2014fusion} and, like iROVER and Hoffmeister
et al.~\cite{hoffmeister2008icnc}, replaces the vote with a learned decision. As in Hoffmeister et al., the decision chooses a
word, not a system, and it is made at every position where the transcripts disagree. SWORD's selector also uses how well the audio
of each variant supports a word, measured by the recognizer's forced score (Section~\ref{sec:methods:selector}).

\subsection{Decoding, N-Best Reranking, and Generative Error Correction}
\label{sec:related:reranking}

A recognizer such as Whisper writes a transcript one token at a time, where a token is a word or a piece of a word, and gives
each token a probability. Greedy decoding keeps the most probable token at each step. Beam search keeps the $B$ most probable
partial transcripts at each step, where $B$ is the beam width, and returns the most probable complete one. The $N$ most probable
complete transcripts form its N-best list, a set of alternative hypotheses from a single recognizer. The probability
that the recognizer gives to its best transcript is used as a measure of its confidence in it~\cite{kumar2020confidence}, and
Whisper uses the mean log-probability of a transcript's tokens to decide whether to decode it again~\cite{radford2023whisper}.
A recognizer can also score a given transcript instead of producing one: with teacher forcing, it receives the audio and the
transcript's words and returns the probability of each token, which measures how well the audio supports each word.
N-best reranking gives each transcript of the N-best list a new score from a second model and keeps the transcript with the
best score. The score is computed from features of the whole transcript, such as the recognizer's own score of it; reranking can,
therefore, return only one of the $N$ transcripts. The N-best rerankers we compare with are learned models of this kind
(Section~\ref{sec:setup:systems}). Such a second model can be fitted with a learning-to-rank objective, which teaches it to place
the correct candidate of each group first. LambdaRank is an objective of this kind, and LambdaMART is its form with boosted
decision trees~\cite{burges2010ranknet}.
Generative error correction instead rewrites the transcript: Chen et
al.~\cite{chen2023hyporadise} introduced HyPoradise, a benchmark in which a
large language model receives the N-best list and writes the final transcript,
and Hu et al.~\cite{hu2024robustger} extended it to
noisy conditions. These methods add a second scoring model or a
large language model to the recognizer.


\section{Method}
\label{sec:methods}
\suppressfloats[t]%

SWORD produces the transcript that a semantic sender transmits for one recording, using a single recognizer. It is a general
algorithm with four components (Figure~\ref{fig:overview}). Variant generators turn the recording into several variants, and
a recognizer with a decoding procedure transcribes each variant (Section~\ref{sec:methods:variants}). An aligner builds a
confusion network from the transcripts (Section~\ref{sec:methods:network}), and a selector, a learned scoring model, keeps
one candidate word in each position (Section~\ref{sec:methods:selector}). This section
defines each component by what it takes and returns.
\space A running example (Figure~\ref{fig:cn}) follows one hypothetical recording through these components: the speaker says
``the patient is not allergic'', and noise makes the recognizer mishear it.
Table~\ref{tab:notation} in the supplement lists the main symbols and terms of this section.
Section~\ref{sec:methods:evaluation} defines how SWORD is evaluated.

\subsection{Problem Setting}
\label{sec:methods:setting}

Given a recording $x$ of one utterance, the sender transmits a transcript $\hat y$ and a speaker embedding, and the receiver synthesizes speech from the two.
The sender observes only $x$, which may contain noise.
It knows neither the spoken words nor the kind or level of the noise.
The receiver is not part of the method and can be replaced by any synthesizer that accepts a transcript and a speaker embedding.
In the running example, the sender observes a noisy recording of ``the patient is not allergic'' and must transmit these five
words without knowing them. If the sender transmits a transcript that reverses the meaning, such as ``the patient is now
allergic'', the listener hears this wrong sentence as fluent speech.

\subsection{Enhancement Variants and Decoding}
\label{sec:methods:variants}

The first component of Figure~\ref{fig:overview}, the variant generators, gives the selector several versions of the same
speech to choose from.
Given the recording $x$, the sender first forms $K$ variants $x_k=g_k(x)$, where each $g_k$ is either the identity or an enhancer, a denoiser.
The identity keeps the unenhanced recording as one variant.
An enhancer can also be applied through observation adding, which mixes its output $e(x)$ back into the recording:
\begin{align}
x_k=(1-w_k)\,x+w_k\,e(x),
\label{eq:methods:oa}
\end{align}
where $w_k\in[0,1]$ is the mixing weight of variant $k$.
Mixing the recording back weakens the processing artifacts of the enhancer~\cite{iwamoto2022artifacts,araki2023residual}.
Several weights of one enhancer count as separate variants and need only one run of that enhancer.
We keep all $K$ variants instead of choosing one, so that an error the recognizer makes on one variant can be corrected from the others.

In the second component, the same recognizer $A$ decodes every variant, which gives $K$ transcripts $h_1,\dots,h_K$ of the
same speech.
In the running example, the sender forms five variants, the unenhanced recording and four enhanced
versions.\footnote{Five is the number of variants of the sender we evaluate (Section~\ref{sec:setup:instantiation}); SWORD works with any
number of variants.} The five transcripts disagree (Figure~\ref{fig:cn}): four of them mishear `not' as `now', three
insert the word `very', which was not spoken, and one, $h_5$, is correct. The sender cannot tell which one is correct.
The decoding procedure can be any one that returns a transcript and the probability of each of its tokens, such as greedy
decoding or beam search (Section~\ref{sec:related:reranking}).
The utterance confidence~\cite{kumar2020confidence} $c_k$ of transcript $h_k$, used below to weight the transcripts, is the mean log-probability of its tokens~\cite{radford2023whisper}:
\begin{align}
c_k=\frac{1}{n_k}\sum_{i=1}^{n_k}\log p_A\bigl(u_{k,i}\mid u_{k,<i},x_k\bigr),
\label{eq:methods:confidence}
\end{align}
where $u_{k,1},\dots,u_{k,n_k}$ are the tokens of $h_k$ (words or pieces of words, and the end-of-transcript token), and $u_{k,<i}$ are the tokens before $u_{k,i}$.
Here $p_A$ is the probability that $A$ gives to a token when it hears $x_k$.
Each transcript is normalized in capitalization, punctuation, and numerals before alignment.

\subsection{Confusion Network}
\label{sec:methods:network}

\PlannedFloat{figure}{figures/fig_cn}{fig:cn}

The third component, the aligner, builds a confusion network, which lines up the $K$ transcripts so that the words that
stand for the same spoken word fall in the same
position, called a slot. Each slot lists its candidates, the words that the transcripts propose for it, and gives every
candidate the total weight of the transcripts that propose it. The empty word $\varepsilon$ is also a candidate: it stands for
a transcript that has no word in that slot. The construction follows ROVER~\cite{fiscus1997rover}, and the structure is a
confusion network~\cite{mangu2000consensus}. Figure~\ref{fig:cn} shows the network of the running example. It is built in
three steps.
\begin{enumerate}[leftmargin=*,nosep]
\item \emph{Weights.} Each transcript $h_k$ receives a vote weight $\omega_k$: a constant, or $\exp(c_k)$, so that a transcript
of which the recognizer is less sure counts less. In the running example, all five weights are equal.
\item \emph{Backbone.} The transcript with the largest weight opens one slot per word; among equal weights, the first one does.
In the running example, $h_1$, ``the patient is now very allergic'', opens six slots.
\item \emph{Alignment.} The other transcripts are added one at a time, in order of decreasing weight, and in their given order
among equal weights. Each is aligned to the
slots with the fewest word changes, the minimum edit distance~\cite{levenshtein1966binary}. A matching word adds the transcript's weight to that candidate, and a different word becomes a new candidate of the slot.
A missing word adds the weight to $\varepsilon$, and an extra word opens a new slot, in which the earlier transcripts propose
$\varepsilon$. A transcript without
words adds its weight to $\varepsilon$ in every slot. In the running example, $h_3$ and $h_5$ have no `very', so their weights
go to $\varepsilon$ in slot $5$, and the `not' of $h_5$ becomes a second candidate in slot $4$.
\end{enumerate}
With $T$ slots, a candidate $a$ (a word or $\varepsilon$), and $\mathcal{S}_t(a)$ the set of transcripts that propose $a$ in
slot $t$, the candidate set is
\begin{align}
\mathcal{C}_t=\bigl\{a:\ \mathcal{S}_t(a)\neq\emptyset\bigr\},\qquad t=1,\dots,T,
\label{eq:methods:candidates}
\end{align}
and the vote share of $a$ is its fraction of the total weight:
\begin{align}
s_t(a)=\frac{\sum_{k\in\mathcal{S}_t(a)}\omega_k}{\sum_{k=1}^{K}\omega_k}.
\label{eq:methods:share}
\end{align}
A slot with more than one candidate is contested. In the running example, slots $4$ and $5$ are contested: in slot $4$, `now'
has a vote share of $0.8$ and `not' of $0.2$, and in slot $5$, `very' has $0.6$ and $\varepsilon$ has $0.4$.
Further transcripts, such as the N-best list of one variant, can enter in the same way with a reduced weight.

The simplest way to obtain a transcript from the network is a vote, which keeps the candidate with the largest vote share in
every slot, as ROVER does~\cite{fiscus1997rover}. In slot $t$, the vote keeps
\begin{align}
a^{\mathrm{vote}}_t=\arg\max_{a\in\mathcal{C}_t}s_t(a).
\label{eq:methods:vote}
\end{align}
In the running example, the vote keeps `now' and `very' and gives ``the patient is now very allergic'', with two errors and the
opposite meaning.
A vote is, therefore, wrong whenever most transcripts share an error, and it keeps a word that most of them insert.

\subsection{Word-Level Selector}
\label{sec:methods:selector}

The fourth component, the selector, decides, in every contested slot, which candidate to keep. It describes each candidate
by a set of features, scores it with a function $f$ learned from recordings whose correct transcript is known, as in
iROVER~\cite{hillard2007irover,hoffmeister2008icnc}, and keeps the candidate with the highest score. In the running example,
the selector must choose between `now' and `not' in slot $4$, and between `very' and $\varepsilon$ in slot $5$.

Each candidate $a$ of slot $t$ is described by a feature vector that joins five groups of features,
\begin{align}
\phi_t(a)=\bigl[&\,\phi^{\mathrm{vote}}_t(a),\ \phi^{\mathrm{var}}_t(a),\ \phi^{\mathrm{conf}}_t(a),\nonumber\\
&\ \phi^{\mathrm{ac}}_t(a),\ \phi^{\mathrm{loc}}_t\,\bigr]\in\mathbb{R}^{D},
\label{eq:methods:features}
\end{align}
where $D$ is the number of features. A group can hold several features, for example one for each variant, so $D$ is larger
than the number of groups. The groups answer five questions about the candidate, and the list names their main features:
\begin{itemize}[leftmargin=*,nosep]
\item \emph{Votes}, $\phi^{\mathrm{vote}}_t(a)$: how much weight do the transcripts give it? The vote share $s_t(a)$, the number of transcripts that propose
$a$, whether $a$ is $\varepsilon$, and the number of candidates of the slot.
\item \emph{Variant identity}, $\phi^{\mathrm{var}}_t(a)$: which variants propose it?
\item \emph{Utterance confidence}, $\phi^{\mathrm{conf}}_t(a)$: how sure is the recognizer of each whole transcript, and how much do the transcripts differ?
The confidences $c_k$ and the word edit distance between pairs of transcripts, normalized by
length~\cite{levenshtein1966binary}.
\item \emph{Word-level acoustic support}, $\phi^{\mathrm{ac}}_t(a)$: how well does the audio support the word? The forced scores $\ell_k(a)$, defined below.
\item \emph{Location}, $\phi^{\mathrm{loc}}_t$: where is the slot in the utterance? Its relative position.
\end{itemize}
Most of these features are read from the transcripts, their token probabilities, and the network. The forced scores
$\ell_k(a)$ of the word-level acoustic support group are the exception: they require further passes of the recognizer. In each
pass, instead of producing a transcript, the recognizer is given the audio of variant $k$ and a transcript that
contains the candidate, and it returns the probability of the candidate's tokens at that place, a procedure called teacher
forcing (Section~\ref{sec:related:reranking}). The forced score of candidate $a$ under variant $k$ is
\begin{align}
\ell_k(a)=\sum_{i=1}^{m}\log p_A\bigl(u_i\mid u_{<i},x_k\bigr),
\label{eq:methods:forced}
\end{align}
where $u_1,\dots,u_m$ are the tokens of $a$ and $u_{<i}$ are the tokens of the transcript before $u_i$. A forced score is at
most $0$; the more probable the recognizer finds the word's tokens in that audio, the closer the forced score is to $0$.
In the running example, the vote share favors `now' in slot $4$, $0.8$ against $0.2$; the forced scores add how well the audio
of each variant supports `now' and `not'. Section~\ref{app:reproducibility} describes how the forced scores of several transcripts
are combined and how a candidate without a forced score is treated.
Every feature is computed from $x$ alone, with no reference transcript, noise label, or receiver output.
The feature set is a design choice: groups can be added or removed, and other features, or a different number $D$ of them,
can describe a candidate.

The function $f$ is learned from data by supervised learning, once, before the sender is used. The data are fitting
recordings: recordings set aside for training, whose correct transcript, the reference $r$, is known. Each fitting recording is
processed as a new recording would be, which gives its confusion network and the feature vector $\phi_t(a)$ of every
candidate. Each candidate of a contested slot then receives a label $y_t(a)$, which is $1$ if $a$ is the correct word of slot
$t$ and $0$ otherwise. To find the correct word of each slot, the reference is aligned with the slots of the confusion network
by minimum edit distance. A reference word fits a slot at no cost if it is one of the slot's candidates
(Section~\ref{app:reproducibility}). With
$\rho_t$ the reference word aligned with slot $t$, or $\varepsilon$ if no reference word is aligned with it, the labels are
\begin{align}
y_t(a)=\begin{cases}1, & a=\rho_t,\\ 0, & a\neq\rho_t,\end{cases}\qquad a\in\mathcal{C}_t.
\label{eq:methods:labels}
\end{align}
A slot whose aligned word $\rho_t$ is not among its candidates has no correct candidate and is left out. In the running
example, the reference ``the patient is not allergic'' is aligned with slots $1$ to $4$ and $6$, so $\rho_4=$ `not' and
$\rho_5=\varepsilon$; `not' and $\varepsilon$ receive label $1$, and `now' and `very' label $0$. In the usual notation of
supervised learning~\cite{murphy2012machine}, the training set is
\begin{align}
\mathcal{D}=\bigl\{(\phi_i,\,y_i)\bigr\}_{i=1}^{M},
\label{eq:methods:trainset}
\end{align}
where example $i$ is one labeled candidate $a$ of a contested slot $t$ of a fitting recording, $\phi_i=\phi_t(a)$ and
$y_i=y_t(a)$, and $M$ is the number of examples.

A learning algorithm fits $f$ to $\mathcal{D}$ with the aim that the correct candidate of a slot receives a higher score than the
other candidates of that slot. The score of candidate $a$ of slot $t$ is
\begin{align}
\sigma_t(a)=f\bigl(\phi_t(a)\bigr).
\label{eq:methods:score}
\end{align}
The function $f$ can be a classifier or a ranker. A classifier is trained to predict the label of a candidate, and its output,
the estimated probability that the candidate is correct, is the score. A ranker is trained on pairs of candidates of the same slot: for every pair of a correct and a wrong candidate,
its training loss grows when the wrong candidate receives
the higher score~\cite{burges2010ranknet}. Its output is a real-valued score that orders the candidates of a slot. For a new
recording, the selector computes the score of every candidate with the learned $f$ and keeps, in every slot, the candidate
with the highest score,
\begin{align}
\hat a_t=\arg\max_{a\in\mathcal{C}_t}\sigma_t(a),\qquad t=1,\dots,T;
\label{eq:methods:select}
\end{align}
with a classifier, this is the candidate with the highest probability of being correct. The kept words, with the empty words
removed, form the transmitted transcript $\hat y$. The vote of Section~\ref{sec:methods:network} is the special case in which $f$ is not learned but fixed: it scores a
candidate by its vote share, $\sigma_t(a)=s_t(a)$, and so keeps `now' in slot $4$ of the running
example. A learned $f$ uses all $D$ features, and can keep `not' when the forced scores show that the audio supports `not'
better. In Figure~\ref{fig:cn}, for illustration, the selector keeps `not' in slot $4$ and $\varepsilon$ in slot $5$, so the
transmitted transcript is the spoken one, while the vote reverses its meaning.

\subsection{Evaluation Measures}
\label{sec:methods:evaluation}

A sender is good if the transcript it transmits contains the spoken words, under every acoustic condition, at an acceptable
cost. SWORD is therefore evaluated by the accuracy of its transmitted transcript, over all recordings and by audio quality, by
paired comparison with other systems on the same recordings, and by its payload and computation.

The accuracy of a transmitted transcript $\hat y$ is measured by its word error rate against the reference $r$.
The minimum edit distance~\cite{levenshtein1966binary} aligns $\hat y$ with $r$, and
\begin{align}
\mathrm{WER}=\frac{S+D_e+I}{N_{\mathrm{ref}}},
\label{eq:methods:wer}
\end{align}
where $S$, $D_e$, and $I$ are the numbers of substituted, deleted, and inserted words, and $N_{\mathrm{ref}}$ is the number of
reference words; the WER can exceed $100\%$ because of insertions; Sections~\ref{app:generalization} and~\ref{app:errors-cost} give the WER clipped at $100\%$ and the pooled WER. Every word error reaches the listener, because the receiver
speaks the transmitted transcript. In the running example, the vote's transcript ``the patient is now very allergic'' has one
substitution, `now' for `not', and one insertion, `very', against five reference words, a WER of $40\%$. The transcript that the
selector keeps is the spoken one, with a WER of $0\%$. The WER of a set of recordings is the mean of the WERs of its recordings,
so that every recording counts equally; it is not the pooled WER over all words that is customary in ASR.
Because the sender does not know the noise, its accuracy is also measured at each level of
audio quality. The recordings are grouped into bands of audio quality, from clean speech to severe noise, and the WER is reported
for each band. The usable share of a band is the fraction of its recordings whose WER is at most a threshold, that is, whose
transcript is close to the spoken words. Section~\ref{sec:setup:measures} gives the bands and the thresholds.

All systems are run on the same recordings, so two systems are compared by the difference of their mean WERs, computed
recording by recording, which removes the variation in difficulty between utterances. The uncertainty of this paired difference
comes from the choice of utterances in a set, and we estimate it with the paired bootstrap~\cite{efron1979bootstrap}: the
utterances of the set are drawn at random with replacement, as many as the set holds, and the difference is recomputed on the
drawn utterances, $1{,}000$ times. All acoustic conditions of a drawn utterance are kept together, because the recordings of one
utterance are not independent of each other. The $95\%$ confidence interval is formed by the $2.5$th and $97.5$th percentiles of
the $1{,}000$ differences, in WER points, and a difference is called significant when this interval excludes zero. We apply no
correction for multiple comparisons, so among many comparisons some intervals exclude zero by chance. We declared the main
comparisons, of WER over all conditions, before computing them. The intervals reflect only the sampling of utterances: the speakers, the
fitted selector, and the decodes are held fixed.
A sender is also judged by what it transmits and what it computes: its payload, the number of bytes it
transmits for a recording, and its computation, in operations per second of audio, peak memory, and processing time per recording.
We measure the processing time because a sender can transmit only after it has processed the recording, so this time delays the message.

\section{Experimental Setup}
\label{sec:setup}
\suppressfloats[t]%

\subsection{Data and Partitions}
\label{sec:setup:data}

\paragraph{Speech.}
\OneLineShorter%
LibriSpeech test-clean~\cite{panayotov2015librispeech} contains about $5.4$~h of read English speech
sampled at $16$~kHz; we count $2{,}620$ utterances in the distributed set. We draw four utterance-disjoint sets from it (Table~\ref{tab:sets}):
the fitting partition, the selection set, and two in-domain sets, In-domain A and In-domain B, which hold test-clean utterances under the same acoustic conditions as the fitting partition.
We fit the selector and every learned compared system on the fitting partition, and, where a system has
several settings, we choose one on the selection set, except for iROVER (adapted) (Section~\ref{app:irover}) and for the configuration of SWORD (Section~\ref{app:disclosures}). The speaker-disjoint set is drawn from
LibriSpeech test-other, the more difficult partition of the corpus, whose speakers are not in test-clean.
The external noise set is drawn from
the noisy LibriSpeech test-clean benchmark of Prasad et al.~\cite{prasad2021investigation} (Freesound noise), restricted to utterances that appear in none of the other sets.
A recording is one utterance under one acoustic condition; counts of
recordings include the clean condition, and a few recordings are excluded for all systems.

\paragraph{Noise.}
We evaluate each LibriSpeech utterance clean and with either
computer-generated white noise or a speech interferer from
MUSAN~\cite{snyder2015musan}, mixed at $0$, $5$, $10$, $15$, $20$, and
$30$~dB SNR. A speech interferer is a single MUSAN speech recording mixed in
as a competing talker. White noise represents stationary interference and the
speech interferer a time-varying one, as in the noise-robust ASR study of
Deng et al.~\cite{deng2000adverse}, which contrasted stationary white noise with nonstationary babble noise at $5$ to $20$~dB;
we add $0$ and $30$~dB. Together
with clean speech, this gives $13$ acoustic conditions. For a given utterance
and condition, we supply the same noisy waveform, stored as a $16$-bit file, to every compared system (exception: Section~\ref{app:disclosures}).

The speaker-disjoint set uses the same conditions. We evaluate it under two
noise draws, that is, two random choices of the added noise; the main
text reports the first unless stated otherwise. The
external noise set keeps the protocol of its benchmark: Prasad et al.~\cite{prasad2021investigation} mixed
each utterance with seven types of recorded noise at five SNRs from
$0$ to $20$~dB.

  \begin{table}[!ht]
\caption{The six sets and their roles. A recording is one utterance under one acoustic condition, the clean one included.}
\label{tab:sets}
\centering
\footnotesize
\renewcommand{\arraystretch}{1.08}
\begin{tabular}{@{}
  >{\raggedright\arraybackslash}p{2.05cm}
  >{\raggedright\arraybackslash}p{5.0cm}@{}}
\toprule
\textbf{Set} & \textbf{Data and Role} \\
\midrule
Fitting partition
& $7{,}800$ recordings: $600$ utterances of LibriSpeech test-clean under $13$ acoustic conditions; $40$ speakers;
fits the selector and every learned compared system. \\
\addlinespace[0.35em]
Selection set
& $5{,}192$ recordings: $400$ utterances under the same conditions; same speakers;
used to choose among the settings of a system; never reported. \\
\addlinespace[0.35em]
In-domain A
& $1{,}948$ recordings:
$150$ utterances under the same conditions; $37$ speakers;
reported; used during development. \\
\addlinespace[0.35em]
In-domain B
& $2{,}597$ recordings:
$200$ utterances under the same conditions; $40$ speakers;
a second, utterance-disjoint draw; reported; used during development. \\
\addlinespace[0.35em]
Speaker-disjoint set
& $3{,}900$ recordings per noise draw:
$300$ utterances of LibriSpeech test-other under the same $13$ conditions and two noise draws; $33$ speakers, none shared with the
other sets;
reported; the confirmation test of SWORD's final configuration. \\
\addlinespace[0.35em]
External noise set
& $2{,}484$ recordings:
$69$ LibriSpeech utterances with Freesound noise under $36$ conditions
(seven recorded noise types at five SNRs, and clean);
speakers shared with the fitting partition; reported; used during development. \\
\bottomrule
\end{tabular}
\end{table}

We report results on the two in-domain sets, the speaker-disjoint set, and the external noise set, on which nothing is
fitted. The two in-domain sets and the external noise set were seen while SWORD was developed
(Section~\ref{app:disclosures}), and the speaker-disjoint set served as the confirmation test of SWORD's final configuration.

\subsection{System Instantiation}
\label{sec:setup:instantiation}

This subsection gives the implementation of each component of Section~\ref{sec:methods} and the reason for each choice.

\paragraph{Enhancement Variants.}
The enhancers create different variants of the same recording, so that the errors of the recognizer differ from
variant to variant (Section~\ref{sec:methods:variants}); the enhanced audio itself is not transmitted.
We use $K=5$ variants. They are the unenhanced recording, the recording enhanced by MTL-Mimic, the mimic-loss enhancer of the
SpeechBrain toolkit~\cite{bagchi2018mimic,ravanelli2021speechbrain},\footnote{The pretrained model
\texttt{mtl-mimic-voicebank}.} and three mixtures of the recording with the output of TF-GridNet~\cite{wang2023tfgridnet} by
observation adding (OA) at mixing weights $w_k=0.25$, $0.5$, and $0.75$ in Equation~\eqref{eq:methods:oa}, written
TF-GridNet+OA 0.25, 0.5, and 0.75. Section~\ref{sec:related:enhancement} describes both enhancers. We use two enhancers of
different design, so that their errors differ, and three mixing weights, because a fixed weight need not help under every
acoustic condition~\cite{araki2023residual}. Table~\ref{tab:s-ablations} reports the change in WER when variants are removed.

\paragraph{Recognizer.}
We chose Whisper~\cite{radford2023whisper} as the recognizer, because it is an open recognizer available in several sizes of
one family, so that the effect of recognizer size can be measured with the rest of the sender fixed, and because it returns the
token probabilities that the confidences and the forced scores need. We use Whisper-tiny, Whisper-base, Whisper-small, and
Whisper-large-v3-turbo, with $39$, $74$, $244$, and $809$~million parameters; the main experiments use Whisper-base. Each
size is the single recognizer of its own sender, with its own selector, which we fit on the fitting partition.

\paragraph{Decoding and Network.}
We decode each variant by beam search with the beam width of Radford et al.~\cite{radford2023whisper}, $5$. While
it decodes, beam search keeps the five most probable partial transcripts instead of only the most probable one, and at the end
it returns the best-scoring complete transcript. Each variant therefore still gives one transcript, its beam decode, and the
five beam decodes are the $K$ transcripts from which the confusion network is built (Section~\ref{sec:methods:network}). We use
beam search instead of greedy decoding, which keeps only the most probable token at each step, because beam search usually
has a lower WER~\cite{battenberg2017exploring,chorowski2017towards}; Section~\ref{sec:results:main} shows this on each of the four test sets. Several compared systems use greedy decodes, and every system uses them for long recordings. Whisper hears at most $30$~s of audio at a
time~\cite{radford2023whisper}, and our beam search decodes a single $30$-s window. We therefore transcribe the recordings longer than
$30$~s, $39$ in In-domain A, $13$ in In-domain B, and none in the other two test sets, from greedy decodes in every
system (SWORD and ROVER over the beam decodes fuse the greedy decodes of three variants, and beam search, Conf-OA, and the N-best rerankers transmit the greedy decode of the unenhanced recording; excluding these recordings changes no comparison of SWORD with Conf-OA or the N-best rerankers by more than $0.05$ points).\footnote{Greedy decoding is the default transcription of Whisper's Python function \texttt{transcribe}: it decodes a
longer recording window by window and decodes a window again with random sampling when its transcript looks unreliable, the
temperature fallback of Radford et al.~\cite{radford2023whisper}. Beam search runs Whisper's decoder with beam width $5$, the
default of Whisper's command-line tool, without the temperature fallback; this setting gives a lower mean WER on both in-domain sets
than beam search with the fallback (Section~\ref{app:generalization}). Section~\ref{app:reproducibility} gives the settings,
and Section~\ref{app:disclosures} states on which sets the configuration was chosen.}
We normalize every transcript and every reference with Whisper's English normalizer~\cite{radford2023whisper}, which Radford
et al.\ designed so that a word error is counted only for a mistranscribed word, not for a difference in formatting or
punctuation. We set the vote
weight of a transcript to $\exp(c_k)$ for the unenhanced, MTL-Mimic, and TF-GridNet+OA 0.5 variants. The other two variants mix the same TF-GridNet output with other weights; they
enter as further transcripts with a constant, reduced weight of $0.5$ (Section~\ref{sec:methods:network}), and the
confidence and forced-score features use only the other three variants (Table~\ref{tab:s-features}).

\paragraph{Selector and Configurations.}
\OneLineLonger%
Table~\ref{tab:s-features} lists the $32$ features of a candidate. As the selector, we use a ranker: LambdaMART~\cite{burges2010ranknet},
a model of boosted decision trees trained to order the candidates of a slot, in LightGBM~\cite{ke2017lightgbm}. A ranker suits
the task, because only the order of the candidates inside a slot affects the selection, and a ranker learns that order
directly. Similar models have been used to choose among the outputs of recognizers: in iROVER, boosted decision stumps chose
which system supplies the word in each slot where the systems disagree~\cite{hillard2007irover}, and Wu et al.\ reranked the
hypotheses of a recognizer with LambdaMART in LightGBM~\cite{wu2022ltr}. Decision trees also need no scaling of the features,
which mix counts, shares, and log-probabilities. We use $300$ trees of at most $8$ leaves and a learning rate of
$0.05$.\footnote{These hyperparameters are not the defaults of LightGBM. We set them before the selector was first fitted and
did not tune them on any data set. They are conservative values within the range recommended for gradient boosting, $4$ to $8$
leaves per tree and a learning rate below $0.1$~\cite{hastie2009esl}; that book pairs the small learning rate with choosing the number of trees by
early stopping, whereas we fixed it at $300$. We chose the model type
earlier, on the network of greedy decodes: among six selector models, including logistic regression, a BiLSTM, and a
Transformer, LambdaMART's WER on the selection set was within $0.05$ points of the lowest, and a rule fixed in advance kept the
simplest model within that margin. Section~\ref{app:reproducibility} gives the further settings.}
We report three configurations of SWORD, which differ in the decodes they fuse. The final one, reported as SWORD, fuses the
five beam decodes. SWORD (greedy decodes) fuses the five greedy decodes, and SWORD (greedy decodes, N-best list), the
configuration that SWORD replaced, fuses the five greedy decodes and, at half weight, the five transcripts kept by a beam
search of the unenhanced recording, its N-best list.\footnote{We ran SWORD (greedy decodes) and SWORD (greedy decodes, N-best list)
at all four recognizer sizes, and SWORD at Whisper-tiny, Whisper-base, and Whisper-small. We also ran SWORD, ROVER over the beam decodes, and Conf-OA at Whisper-large-v3-turbo on
In-domain A, In-domain B, and the speaker-disjoint set (Section~\ref{app:disclosures}).}

\subsection{Compared Systems}
\label{sec:setup:systems}

We compare SWORD with ten other systems and with four codec routes. SWORD and the
ten systems are our implementations with the same Whisper-base recognizer, and they fall into four types, by how the
transmitted transcript is obtained; Table~\ref{tab:systems} lists the systems of each type, the decodes they use, and the paper
each one follows.

  \begin{table}[!t]
\caption{The compared systems, grouped by how the transmitted transcript is obtained, with the paper each system follows. OA: observation adding.}
\label{tab:systems}
\centering
\footnotesize
\renewcommand{\arraystretch}{1.08}
\begin{tabular}{@{}
  >{\raggedright\arraybackslash}p{2.05cm}
  >{\raggedright\arraybackslash}p{3.2cm}
  >{\raggedright\arraybackslash}p{2.4cm}@{}}
\toprule
\textbf{System} & \textbf{Decodes used} & \textbf{Decision} \\
\midrule
\multicolumn{3}{@{}l}{\emph{Single decode}} \\
Greedy decoding~\cite{radford2023whisper}
& greedy decode of the unenhanced recording
& none \\
\addlinespace[0.12em]
Beam search~\cite{radford2023whisper}
& beam decode of the unenhanced recording
& none \\
\addlinespace[0.12em]
Best single variant (greedy decoding)~\cite{kumar2014fusion}
& greedy decode of one variant, chosen on the selection set
& none \\
\addlinespace[0.12em]
Conf-OA~\cite{li2026oa}
& greedy decode of one TF-GridNet variant with a per-recording mixing weight
& one mixing weight per recording, rule \\
\midrule
\multicolumn{3}{@{}l}{\emph{One transcript per recording}} \\
Utterance-level router~\cite{sato2022learning}
& greedy decodes of three variants, their vote, or a codec route
& one transcript per recording, learned \\
\addlinespace[0.12em]
N-best reranker (two variants)~\cite{wu2022ltr}
& N-best lists of the unenhanced recording and TF-GridNet+OA 0.5
& one transcript per recording, learned \\
\addlinespace[0.12em]
N-best reranker (five variants)~\cite{wu2022ltr}
& N-best lists of the five variants
& one transcript per recording, learned \\
\midrule
\multicolumn{3}{@{}l}{\emph{Word-level vote}} \\
ROVER (greedy decodes)~\cite{fiscus1997rover,kumar2014fusion}
& greedy decodes of the five variants
& one word per slot, vote \\
\addlinespace[0.12em]
ROVER (beam decodes)~\cite{fiscus1997rover,kumar2014fusion}
& beam decodes of the five variants
& one word per slot, vote \\
\midrule
\multicolumn{3}{@{}l}{\emph{Word-level learned decision}} \\
iROVER (adapted)~\cite{hillard2007irover}
& beam decodes of the five variants
& one variant per slot, learned \\
\addlinespace[0.12em]
SWORD (greedy decodes)
& greedy decodes of the five variants
& one word per slot, learned \\
\addlinespace[0.12em]
SWORD (greedy decodes, N-best list)
& greedy decodes of the five variants and the N-best list of the unenhanced recording
& one word per slot, learned \\
\addlinespace[0.12em]
SWORD
& beam decodes of the five variants
& one word per slot, learned \\
\midrule
\multicolumn{3}{@{}l}{\emph{Waveform transmission}} \\
Opus, $6$ and $12$~kbps~\cite{valin2012opus}
& none; the recording, compressed
& none \\
\addlinespace[0.12em]
EnCodec, $1.5$ and $6$~kbps~\cite{defossez2023encodec}
& none; the recording, compressed
& none \\
\bottomrule
\end{tabular}
\end{table}

  \begin{table*}[!t]
\caption{%
WER (\%) of the compared systems with Whisper-base on the two in-domain sets, the speaker-disjoint set, and the external noise set.
In each column, the lowest value is in bold, and a dash marks the set on which Conf-OA was not run.
A dagger marks a value that is not significantly different from SWORD's; every other value is significantly different from SWORD's.}
\label{tab:main}
\centering
\small
\begin{tabular}{@{}l@{\hspace{2.2em}}c@{\hspace{2.2em}}c@{\hspace{2.2em}}c@{\hspace{2.2em}}c@{}}
\toprule
\textbf{System} & \textbf{In-domain A} & \textbf{In-domain B} & \textbf{Speaker-disjoint} & \textbf{External} \\
\midrule
Greedy decoding & $16.27$ & $17.17$ & $31.42$ & $20.97$ \\
Beam search & $14.20$ & $15.19$ & $27.56$ & $18.54$ \\
\addlinespace
Best single variant (greedy decoding) & $15.95$ & $16.87$ & $30.86$ & $16.61$ \\
Conf-OA & $15.33$ & $16.38$ & $29.95$ & {--} \\
\addlinespace
ROVER (greedy decodes) & $14.23$ & $14.99$ & $27.40$ & $15.63$ \\
ROVER (beam decodes) & $12.74$ & $13.23$ & $24.63$ & $\mathbf{14.42}^{\dagger}$ \\
N-best reranker (five variants) & $12.63^{\dagger}$ & $13.27$ & $24.98$ & $14.72^{\dagger}$ \\
iROVER (adapted) & $12.78$ & $13.23$ & $24.27$ & $14.96$ \\
\addlinespace
SWORD (greedy decodes) & $13.23$ & $14.05$ & $25.70$ & $15.53$ \\
SWORD (greedy decodes, N-best list) & $12.84$ & $13.34$ & $24.67$ & $15.23$ \\
SWORD & $\mathbf{12.41}$ & $\mathbf{12.79}$ & $\mathbf{23.73}$ & $14.53$ \\
\bottomrule
\end{tabular}
\end{table*}

The first type transmits a single decode, without combining transcripts: greedy decoding or beam search of the unenhanced
recording, the decode of the best single variant, and Conf-OA~\cite{li2026oa}, which decodes one mixture of the recording and
the enhanced signal with a mixing weight set per recording. These systems show what a sender reaches without combining
transcripts. The second type chooses one whole transcript per recording with a learned model: the utterance-level router,
which adapts the learned signal switching of Sato et al.~\cite{sato2022learning}, and the N-best rerankers. They show what a
learned choice among whole transcripts reaches. The third type is the word-level vote, ROVER~\cite{fiscus1997rover}, on SWORD's
confusion network (Equation~\eqref{eq:methods:vote}); its difference from SWORD on the same decodes measures what the learned
selector adds. The fourth type, a learned decision in every slot, comprises iROVER (adapted) and
SWORD with its three configurations (Section~\ref{sec:setup:instantiation}).

As the conventional alternative to semantic transmission, the four codec routes transmit the recording as a waveform compressed
by Opus~\cite{valin2012opus} at $6$ and $12$~kbps or by EnCodec~\cite{defossez2023encodec} at $1.5$ and $6$~kbps.
Payload is the number of transmitted bytes; a system that transmits text sends its transcript and a speaker embedding of
$256$~bytes (Section~\ref{app:reproducibility}).

\OneLineLonger%
iROVER (adapted) follows iROVER~\cite{hillard2007irover}, the learned system combination closest to SWORD, which we implemented
for a sender with one recognizer. It works on SWORD's confusion network of the beam
decodes: in each contested slot, a classifier chooses which variant supplies the word, with one class for each of the five
variants and a null class that outputs no word. As in iROVER, the training target of a slot is the set of variants whose entry
matches the reference word aligned with the slot, or the null class if no variant matches it. The classifier is a set of
boosted decision stumps, trained with AdaBoost.MH in icsiboost, an open-source reimplementation of BoosTexter, which iROVER
used~\cite{hillard2007irover}; its number of iterations has the lowest average classification error in ten-fold cross-validation on the fitting
partition. Its features follow iROVER's feature classes and are computed from what Whisper provides: forced scores and N-best
posteriors take the place of iROVER's word confidences from lattices, and features without a counterpart in Whisper, such as
separate acoustic and language-model scores, are left out (Section~\ref{app:irover}). The comparison with iROVER (adapted) measures what SWORD's decision adds over iROVER's.
Section~\ref{app:systems} describes three further compared systems.

\subsection{Outcome Measures and Evaluation}
\label{sec:setup:measures}

This subsection states how we apply the measures of Section~\ref{sec:methods:evaluation}: the WER of a codec route, the bands of audio quality, the thresholds of the usable share, and the measurement of the processing time.
For a codec route, we first transcribe the decoded waveform
with Whisper-base, so codec
WER is an ASR-based intelligibility proxy, not a human
listening score. Section~\ref{app:errors-cost} gives the pooled WER, and Section~\ref{app:generalization} the WER with the error clipped at
$100\%$ per recording.

\OneLineLonger%
The four bands of audio quality are Clean (no added noise),
Good (the Clean band and the recordings at $30$ and $20$~dB), Moderate ($15$ and $10$~dB), and Severe ($5$ and $0$~dB).
We report each band separately for white noise and for the speech interferer; on the external noise set,
the seven noise types are pooled, and the Good band holds the clean recordings and those at $20$~dB.
The usable share uses a WER threshold of $20\%$;
we also report it at $10\%$, since no single threshold is standard.
Paired intervals within a band resample its utterances.

\OneLineLonger%
We measure the processing time of a sender one recording at a time, on one workstation GPU and on one and four threads of shared CPU nodes,
and report the median per recording (Section~\ref{app:cost}).

\section{Results}
\label{sec:results}
\suppressfloats[t]%

\subsection{Accuracy over All Conditions}
\label{sec:results:main}
\label{sec:results:generalization}

Table~\ref{tab:main} presents the WER over all conditions of the four test sets with Whisper-base; a difference from SWORD is significant as defined in Section~\ref{sec:methods:evaluation}.
The key findings are as follows.
SWORD has the lowest WER on the in-domain sets and the speaker-disjoint set.
Beam search is below greedy decoding on each set, and SWORD is below both.
Against greedy decoding of the same recognizer, SWORD lowers the WER by $3.9$ to $7.7$ points on the four sets, all significant,
for example from $16.3\%$ to $12.4\%$ on In-domain A
and from $31.4\%$ to $23.7\%$ on the speaker-disjoint set.

SWORD is $1.8$ to $4.0$ points below beam search on the four sets, more on the speaker-disjoint and external noise sets than on the in-domain sets.
Against Conf-OA, on the three sets on which we ran it, SWORD is $2.9$ to $6.2$ points lower; all these differences are significant.
The gain does not rest on beam search: SWORD (greedy decodes), which, like our implementation of Conf-OA, uses greedy decodes, is also significantly below Conf-OA.

Three differences in Table~\ref{tab:main} are not significant.
SWORD's WER is below that of the N-best reranker over the five variants on each of the four sets, but not significantly on In-domain A and the external noise set.
On the external noise set, ROVER over the beam decodes has a lower WER than SWORD, not significantly.

The speaker-disjoint set also confirms SWORD's final configuration (Section~\ref{sec:setup:instantiation}): SWORD is $0.94$ points below SWORD (greedy decodes, N-best list), the configuration it replaced ($95\%$ interval $[-1.21, -0.66]$).

\subsection{Accuracy by Audio Quality}
\label{sec:results:bands}

\PlannedFloat{table*}{tables/tab_bands}{tab:bands}
  \begin{figure*}[!t]
\centering
\includegraphics[width=\textwidth]{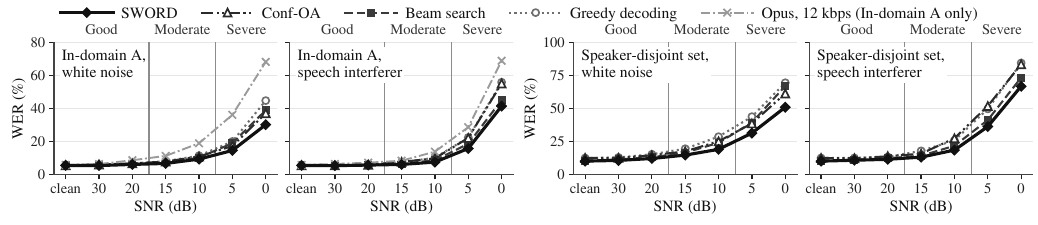}
\caption{WER (mean per recording) at each SNR with Whisper-base, under white noise and under the speech interferer, on In-domain A and on the speaker-disjoint set.
The vertical lines separate the Good, Moderate, and Severe bands; the points are means without intervals.
}
\label{fig:bands-snr}
\end{figure*}

Table~\ref{tab:bands} presents the WER by audio-quality band with Whisper-base on In-domain A and the speaker-disjoint set, and SWORD's usable share, the percentage of the recordings of a band whose WER is at most $20\%$ (Sections~\ref{sec:methods:evaluation} and~\ref{sec:setup:measures}).
Figure~\ref{fig:bands-snr} presents the WER at each SNR, and Tables~\ref{tab:s-bands-wer} and~\ref{tab:s-bands-paired} give In-domain B, the external noise set, and the paired differences with their intervals.
The key findings are as follows.

SWORD's gain over greedy decoding and beam search grows from the Good to the Severe bands.
In the Clean and Good bands of the two in-domain sets, SWORD and beam search are not significantly different; on the speaker-disjoint set, SWORD is significantly below beam search in every band.
In the Moderate bands of the four sets, SWORD is significantly below beam search, and in the Severe bands, by $3.2$ to $12.0$ points.
In the Severe bands of the four sets, SWORD is $9.6$ to $15.5$ points below greedy decoding, all significant.
In the Severe bands of the three sets with Conf-OA, SWORD is $4.8$ to $16.1$ points below Conf-OA, all significant. With greedy decodes on both sides, SWORD (greedy decodes) is also significantly below Conf-OA in every Moderate and Severe band of the three sets, by $3.3$ to $13.2$ points in the Severe bands (a comparison made after the main ones; not tabulated).

In no band of the four sets is SWORD significantly worse than any system of Table~\ref{tab:bands}, including the three other systems that fuse the five variants (for iROVER (adapted), Section~\ref{app:irover}).
In both Severe bands of the speaker-disjoint set, SWORD has the lowest WER of all these systems.

A recording counts as usable when its WER is at most $20\%$, so that at least four of every five spoken words are transcribed correctly.
SWORD's usable share is above one half in every band of In-domain A, including the two Severe bands (Table~\ref{tab:bands}), where that of beam search is below one half, $49.5\%$ and $47.2\%$ (Table~\ref{tab:s-bands-usable}).
In severe noise, SWORD thus gives a usable transcript for more than half of the recordings of In-domain A, and beam search for fewer than half.
In $11$ of the $88$ conditions of the four sets (both noise draws of the speaker-disjoint set), SWORD alone, and neither greedy decoding nor beam search, has at least half of its transcripts within $10\%$ WER. The reverse never occurs (Table~\ref{tab:s-bands-usable}).

\subsection{Payload against Codec Routes}
\label{sec:results:payload}

  \begin{table}[!t]
\caption{%
Payload and WER by audio-quality band on In-domain A for greedy decoding, SWORD, and four codec routes (white: white noise; speech: speech interferer).
In each column, the lowest value is in bold; a dagger marks a WER that is not significantly different from SWORD's, and every other WER is significantly higher.}
\label{tab:payload}
\centering
\footnotesize
\setlength{\tabcolsep}{3.6pt}
\begin{tabular}{@{}l c ccccc@{}}
\toprule
 & Payload & \multicolumn{5}{c}{WER (\%) by band} \\
\cmidrule(l){3-7}
 & (bytes) & Clean & \multicolumn{2}{c}{Moderate} & \multicolumn{2}{c}{Severe} \\
\textbf{System} & & & white & speech & white & speech \\
\midrule
Greedy decoding & $382$ & $5.73^{\dagger}$ & $9.90$ & $8.92$ & $32.52$ & $39.25$ \\
SWORD & $\mathbf{376}$ & $\mathbf{5.65}$ & $\mathbf{8.16}$ & $\mathbf{6.96}$ & $\mathbf{22.51}$ & $\mathbf{28.70}$ \\
\addlinespace[0.2em]
Opus, $6$ kbps & $6{,}294$ & $10.04$ & $35.87$ & $25.49$ & $79.33$ & $83.73$ \\
Opus, $12$ kbps & $12{,}296$ & $5.90^{\dagger}$ & $15.26$ & $11.24$ & $52.31$ & $48.88$ \\
EnCodec, $1.5$ kbps & $1{,}552$ & $16.28$ & $47.84$ & $33.52$ & $88.00$ & $81.99$ \\
EnCodec, $6$ kbps & $6{,}209$ & $6.91$ & $14.29$ & $11.56$ & $45.89$ & $56.32$ \\
\bottomrule
\end{tabular}
\end{table}

Table~\ref{tab:payload} presents the payload and the WER by band of greedy decoding, SWORD, and four codec routes on In-domain A; the WER of a codec route is the proxy of Section~\ref{sec:setup:measures}.
The key findings are as follows.
SWORD keeps the payload of text transmission, about $370$ bytes per recording,
$4$ to $33$ times fewer bytes than the four codec routes.
Its WER is also significantly lower than theirs in $55$ of the $56$ band comparisons on the in-domain sets (Table~\ref{tab:s-payload}).

The exception is clean audio on In-domain A, where SWORD and Opus at $12$~kbps, the codec route with the largest payload, are not significantly different.
The advantage grows with the noise: in the Severe bands of the two in-domain sets, SWORD is $20.2$ to $29.8$ points below Opus at $12$~kbps.

\subsection{Contribution of Fusion and of the Selector}
\label{sec:results:diversity}
\label{sec:results:mechanism}

  \begin{figure*}[!t]
\centering
\includegraphics[width=\textwidth]{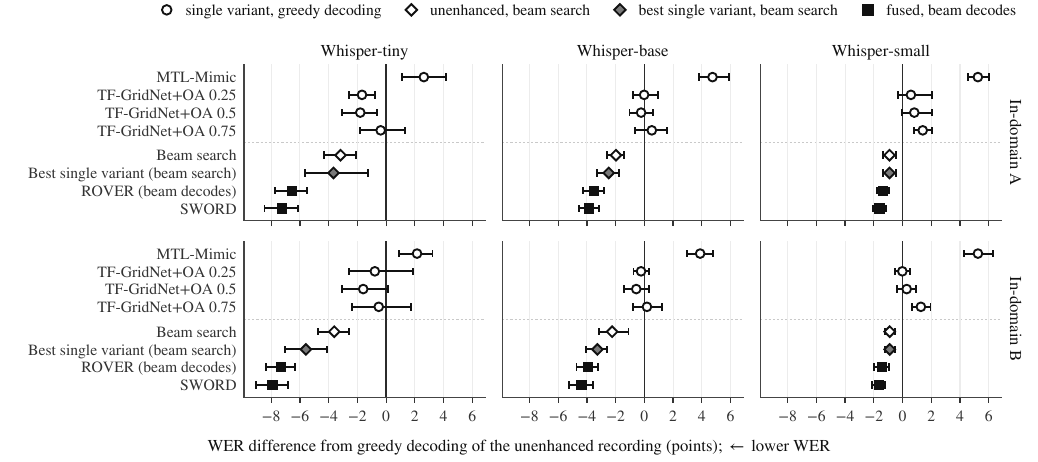}
\caption{WER difference from greedy decoding of the unenhanced recording, with the $95\%$ interval of the paired difference; left of zero is better.
Squares: the two fused systems; circles: single variants; diamonds: beam search, which shows how much of the gain the decoding method alone gives.
The points of TF-GridNet+OA 0.25 and 0.75, and of the best single variant with beam search at Whisper-base, cover the recordings of at most $30$\,s; at Whisper-small, that variant is the unenhanced recording. At Whisper-base, the single variants and beam search are differences from the earlier greedy decode of the unenhanced recording (Section~\ref{app:disclosures}; $16.2\%$ and $17.4\%$), and SWORD and ROVER over the beam decodes from the greedy decode of Table~\ref{tab:main}.
OA: observation adding with the stated mixing weight.}
\label{fig:diversity}
\end{figure*}

\OneLineLonger%
Figure~\ref{fig:diversity} presents each single variant, beam search, and two systems that fuse all five variants as WER differences from greedy decoding of the unenhanced recording.
The key findings are as follows.
Fusing the five variants lowers the WER more than any one of them does alone: SWORD is significantly below the best single variant on each set (Table~\ref{tab:s-variants}).
This holds also on the in-domain sets, where the single variants alone, with greedy decoding, change the WER little or raise it.
Fusion also changes the error types: on each of the three sets of Table~\ref{tab:s-errors}, SWORD inserts about a third as many words that were not spoken as greedy decoding and substitutes fewer, but deletes more.

Fusion alone, without the selector, already lowers the WER.
ROVER over the beam decodes, which votes over the five beam decodes without any fitting, is $1.5$ to $4.1$ points below beam search on the four sets, all significant.
It is also below Conf-OA on each of the three sets on which we ran Conf-OA (Table~\ref{tab:main}).

The learned selector lowers the WER further, most on unseen speakers.
Over all conditions, SWORD is $0.3$, $0.4$, and $0.9$ points below ROVER over the beam decodes on In-domain A, In-domain B, and the speaker-disjoint set, all significant.
By band, SWORD is significantly below ROVER over the beam decodes in $10$ of the $25$ bands and significantly above it in none (Tables~\ref{tab:bands} and~\ref{tab:s-bands-wer}).
With the error of each recording clipped at $100\%$, ROVER over the beam decodes has a significantly lower WER than SWORD on the external noise set (Section~\ref{app:generalization}).

SWORD also has a lower WER than iROVER (adapted): it is $0.37$ to $0.53$ points below it on the four test sets, including both noise draws of the speaker-disjoint set, all significant, and most in the Severe bands (Section~\ref{app:irover}).

\subsection{Recognizer Size}
\label{sec:results:size}

\PlannedFloat{table*}{tables/tab_sizes}{tab:sizes}

Table~\ref{tab:sizes} presents the WER of the systems at four recognizer sizes on the two in-domain sets and the paired differences of SWORD from greedy decoding and beam search of the same recognizer. Table~\ref{tab:s-sizes-bands} in the supplement gives these differences by band.
The key findings are as follows.
SWORD's gain shrinks as the recognizer grows and, from Whisper-tiny to Whisper-small, is largest in the Severe bands.
In these bands of the two in-domain sets and the external noise set, SWORD is $9.8$ to $14.3$ points below beam search at Whisper-tiny
and $1.5$ to $3.3$ points at Whisper-small, all significant.
At no size and in no band is SWORD significantly worse than greedy decoding or beam search of the same recognizer.

At Whisper-large-v3-turbo, SWORD stays significantly below greedy decoding and Conf-OA on the three sets of this experiment.
SWORD is also below beam search on all three sets, by $0.2$ to $0.7$ points over all conditions, significantly on In-domain A and the speaker-disjoint set.
Fusion and the selector add little at this size: the vote alone, ROVER over the beam decodes, is not significantly below beam search on any set, and SWORD is significantly below the vote only on the speaker-disjoint set.
In a single band, the Severe band under white noise on In-domain B, the vote has a significantly lower WER than SWORD, by $0.5$ points.

\subsection{Processing Time}
\label{sec:results:cost}

\PlannedFloat{table}{tables/tab_cost}{tab:cost}

Table~\ref{tab:cost} presents the processing time per recording, the operations, and the WER of SWORD, of five single-decode systems, of ROVER over the greedy decodes, and of iROVER (adapted).
The key findings are as follows.
SWORD is slower than every single-decode system, because it runs two enhancers and five decodes.
On one GPU, SWORD takes $1.44$~s per recording, against at most $0.22$~s for greedy decoding or beam search and $0.67$~s for Conf-OA, which runs TF-GridNet and three decodes,
and it needs more operations and CPU time.
On a CPU, most of SWORD's time is spent in the enhancer TF-GridNet, $73\%$ on one CPU thread; on one GPU, the enhancer takes a smaller part.

ROVER over the greedy decodes, which decodes the same five variants, costs about as much in operations and on one GPU, but less on CPU threads, and has the higher WER.
iROVER (adapted) runs the same enhancers, decodes, and forced scores as SWORD and costs as much; Conf-OA needs about four fifths of SWORD's time on CPU threads and less than half of it on one GPU, and has a higher WER.
Against greedy decoding with Whisper-large-v3-turbo, SWORD with Whisper-base needs less memory (Table~\ref{tab:s-cost}) but more operations and time, and has a higher WER.
At Whisper-large-v3-turbo, SWORD's decodes and forced scores alone take several times as long as beam search (Section~\ref{app:disclosures}).

\section{Discussion}
\label{sec:discussion}
\suppressfloats[t]%
\begingroup\emergencystretch=1.5em
Based on the results of Section~\ref{sec:results}, the following points can be observed:

First, the more errors the recognizer makes, the larger SWORD's gain.
From the Good to the Severe bands, the WER of greedy decoding and beam search rises, and SWORD's gain over them grows with it (Section~\ref{sec:results:bands}).
This fits SWORD's structure, which chooses among the alternatives that the variants propose.
SWORD can correct a word only where another variant proposes the correct one, so its gain is bounded by the errors of the recognizer, which are few in clean audio and many in severe noise.
The result matters because noise is what makes the transcript of a semantic sender unreliable.

Second, SWORD has a lower WER than Conf-OA of Li et al.~\cite{li2026oa}: the difference is significant on every set on which we ran Conf-OA, over all conditions and in the Severe bands (Sections~\ref{sec:results:main} and~\ref{sec:results:bands}).
SWORD is also significantly below the N-best reranker over the five variants on two of the four sets, In-domain B and the speaker-disjoint set.
Both methods choose once per recording: Conf-OA keeps one mixture of the recording and its enhanced version, and the N-best reranker one whole transcript.
A word that is correct only in a signal or a transcript that they did not keep is lost to them, whereas SWORD can take each word from a different variant.
The difference from Conf-OA holds for our implementation of it, with Whisper-base and TF-GridNet instead of the recognizers and enhancers of Li et al.~\cite{li2026oa} (Section~\ref{app:systems}).

Third, at the payload of text transmission, SWORD has a lower WER than the codec routes in nearly every band, increasingly so as the noise grows (Section~\ref{sec:results:payload}).
Its gain in noise therefore costs no bandwidth: the message is still a transcript and a speaker embedding.
A codec route, in contrast, transmits the recording as a waveform, noise included, and its WER is that of a transcript of the decoded waveform (Section~\ref{sec:setup:measures}).

Fourth, most of SWORD's gain over beam search comes from fusing the variants, and the learned selector adds to it (Section~\ref{sec:results:mechanism}).
The vote alone, ROVER over the beam decodes, needs no transcribed recordings for fitting, so a sender without such recordings can still use it.
The selector, unlike the vote, can keep a word that only a minority of the variants propose.
Against iROVER (adapted), which decides the same contested slots of the same confusion network, SWORD's advantage (Section~\ref{sec:results:mechanism}) lies in the decision itself: on every test set, SWORD keeps the correct candidate in more of the labeled contested slots (Section~\ref{app:irover}).
The original iROVER~\cite{hillard2007irover} was designed for the outputs of several recognizers, with features from their lattices that have no counterpart in Whisper (Sections~\ref{sec:related:combination} and~\ref{app:irover}), so this comparison holds for our adaptation of it.

Fifth, the main cases in which SWORD is not significantly better than another method each have a plausible reason.
In clean audio (Sections~\ref{sec:results:bands} and~\ref{sec:results:payload}), there is little to correct (first point), and a codec route has no noise to transmit.
The N-best reranker, which is close to SWORD on In-domain A and the external noise set (Section~\ref{sec:results:main}), draws on the same five variants.
On these two sets, it already obtains most of SWORD's gain over beam search, as the vote does (fourth point), so choosing word by word adds too little to be significant.
On the external noise set, the vote is at least as accurate as SWORD (Sections~\ref{sec:results:main} and~\ref{sec:results:mechanism}).
We attribute the missing gain of the selector to its fitting data: the fitting partition holds clean recordings and recordings with white noise or the speech interferer, but none of the seven recorded noise types of that set (Table~\ref{tab:sets}).

Sixth, SWORD is slower than every system that transmits a single decode (Section~\ref{sec:results:cost}).
SWORD thus trades processing time at the sender, not bandwidth, for accuracy in noise.
This trade suits a sender that tolerates a delay before sending, such as one sending stored voice messages over a narrow link from a ship or a remote site.

Lastly, SWORD complements the recognizer it is added to: at each of the four sizes, its WER over all conditions is below that of greedy decoding and beam search of that recognizer, significantly in all comparisons but one (Section~\ref{sec:results:size}, Table~\ref{tab:sizes}).
Its gain is largest with the smallest recognizer and shrinks as the recognizer grows; with Whisper-large-v3-turbo, it is small.
A larger recognizer alone can have a lower WER than SWORD with a smaller one, as Whisper-small has against SWORD with Whisper-base, and SWORD added to Whisper-small lowers its WER further (Tables~\ref{tab:sizes} and~\ref{tab:cost}).
SWORD is therefore most useful where the recognizer is fixed, the audio is noisy, and a delay is acceptable (sixth point); with Whisper-base, it needs less memory than greedy decoding with Whisper-large-v3-turbo, but more than Whisper-small with 8-bit weights (Table~\ref{tab:s-cost}).
Where a larger recognizer fits in the sender's memory, SWORD can be added to it for a smaller further gain, at several times its decoding time.

This study has several limitations worth considering.
The evaluation covers English read speech, one recognizer family, and an error-free link.
We evaluate the transmitted message: the receiver is a fixed component shared by all systems, and no listening test was run.
Apart from the external noise set, the added noise is white noise or a single competing talker.
The selector needs transcribed recordings for fitting, $7{,}800$ in this study (Table~\ref{tab:sets}).
\par\endgroup

\section{Conclusions}
\label{sec:conclusion}
\suppressfloats[t]%
This study presented SWORD, a semantic speech sender that makes its transcript more accurate in acoustic noise with a single recognizer.
SWORD joins two ideas that earlier work used separately: combining the transcripts that one recognizer produces for enhanced versions of a recording, and a learned decision wherever these transcripts disagree.
The decision also weighs how well each version's audio supports each word.
In our experiments, SWORD lowered the WER of the recognizer it was added to, most in severe noise and with small recognizers, and in no audio-quality band was it significantly worse than the recognizer's standard decodings.
It also had a lower WER than Conf-OA and our adaptation of iROVER.
It kept the payload of text transmission, a fraction of that of the codec routes, with a lower WER than theirs in nearly every audio-quality band, but took longer per recording than a single decode.
For a semantic sender in noise, SWORD thus gives the listener fewer misheard words without more bandwidth, at the price of a delay before sending.

Future work includes lighter enhancers to shorten the processing time, fitting the selector on more noise types and measuring how much transcribed data it needs, conversational speech with listening tests, and other recognizer families.

\section*{Code Availability}
The code of SWORD, of the main compared methods, and of the scoring, together with the lists of recordings, noise files, and
random seeds from which every test recording can be recreated from public corpora, will be made publicly available upon
acceptance of this paper.

\section*{Acknowledgments}
During the preparation of this work, the authors used an AI assistant (Claude, Anthropic) to help with writing and editing
the text and with writing and debugging the code. After using this tool, the authors reviewed and edited the text and
reviewed and tested the code as needed, and take full responsibility for the content of this publication.

\phantomsection
\bibliographystyle{unsrt}
\bibliography{references}

\clearpage
\setcounter{table}{0}
\renewcommand{\thetable}{S\arabic{table}}
\renewcommand{\theHtable}{S\arabic{table}}
\setcounter{figure}{0}
\renewcommand{\thefigure}{S\arabic{figure}}
\renewcommand{\theHfigure}{S\arabic{figure}}
\setcounter{equation}{0}
\renewcommand{\theequation}{S\arabic{equation}}
\renewcommand{\theHequation}{S\arabic{equation}}
\setcounter{subsection}{0}
\renewcommand{\thesubsection}{S\arabic{subsection}}
\renewcommand{\theHsubsection}{S\arabic{subsection}}
\section*{Supplementary Material}
\label{app:supplement}

\subsection{Reproducibility Details}
\label{app:reproducibility}
\setlength{\emergencystretch}{2em}%
\small%
\captionsetup{font=footnotesize}%
The settings below complete Section~\ref{sec:setup}.
{\raggedright
\begin{description}\setlength{\itemsep}{0pt}
\item[Noise:] white noise and MUSAN speech recordings, drawn with a fixed seed per utterance and SNR; seed base $42$, and $4242$ for the first noise draw of the speaker-disjoint set, which uses the same MUSAN recordings.
\item[Enhancers:] TF-GridNet (\texttt{wyz/tfgridnet\_for\_urgent24}) in segments of $2.4$~s with a hop of $0.8$~s;
MTL-Mimic (\texttt{speechbrain/mtl-mimic-voicebank}) in chunks of $15$~s that advance by $14$~s, with a cross-fade of $1$~s. The last chunk is the one that reaches the end of the recording.
\item[Greedy decoding:] Whisper's default transcription in English, with $30$-s windows and a temperature fallback from $0$ to $1$ in steps of $0.2$,
triggered by a compression ratio above $2.4$ or a mean log-probability below $-1$; no-speech threshold $0.6$.
\item[Beam search:] temperature $0$, one $30$-s window, no timestamps, no temperature fallback.
\item[Vote weights:] as in Section~\ref{sec:setup:instantiation}; $0.5$ also for a transcript without a finite confidence.
For a greedy decode, $c_k$ is the mean of the decoder's values over its windows.
\item[Forced scores:] computed with the transcripts and the audio of the same three variants, so they need nine recognizer passes per recording.
When several transcripts contain a candidate, its forced score is their mean; a candidate without a forced score, such as the
empty word, takes the median of the fitting partition.
A written word scores the sum of the log-probabilities of its tokens.
A monotone alignment maps the written words to the normalized words of the network, and a normalized word takes the sum of the scores of its written words; a normalized word without a written word has no forced score.
The two confidence features of the supporting transcripts are set to $-5$ when none of the three transcripts proposes the candidate, and a missing or undefined no-speech probability to $0$.
\item[N-best list:] in SWORD (greedy decodes, N-best list), a transcript of the N-best list votes with weight $0.5\exp(c)$, and the selector has six further features: for each of the five ranks, whether that transcript proposes the candidate, and their number.
\item[Recordings longer than 30~s:]
for these, SWORD and ROVER over the beam decodes keep a network of the greedy decodes of the unenhanced, MTL-Mimic, and TF-GridNet+OA 0.5 variants without forced scores; the other two variants are not decoded and cast no vote.
Beam search, Conf-OA, and the N-best rerankers return the greedy decode of the unenhanced recording.
\item[Alignment:] aligning a word to a slot costs $0$ if the word is already a candidate of the slot, skipping a slot costs $0$ if the slot holds the empty word, and every other move, including a new slot, costs $1$; ties prefer a match, then a skip, then a new slot.
An empty transcript (Section~\ref{sec:methods:network}) adds its weight also before the first transcript with words.
\item[Labels and selection:] the alignment of the reference with the slots (Section~\ref{sec:methods:selector}) is found by dynamic programming over the
slots and the reference words: matching a slot to a reference word costs $0$ if one of its candidates is that word and $1$
otherwise, leaving a slot without a reference word costs $0$ if the empty word is among its candidates and $1$ otherwise, and
leaving a reference word without a slot costs $1$. Its cost is the smallest word edit distance between the reference and any
path through the network, a path taking one candidate from every slot. Among alignments of equal cost, a match is preferred,
then the empty word; among candidates of equal score, the selector keeps the first.
\item[Selector:] the candidates of one contested slot form one group of the ranker; depth at most $4$,
at least $40$ rows per leaf, and L2 regularization $5$, in addition to the settings of Section~\ref{sec:setup:instantiation}.
\item[Statistics:] bootstrap seed $1234$.
\item[Speaker embedding:] the speaker embedding of Zonos~\cite{zyphra2025zonos}, a TTS model that reconstructs the speech at the
receiver and is conditioned on this embedding; in our setup, it has $128$ dimensions, which we store as $16$-bit floating-point
values.
\item[Software:] torch 2.7.0, openai-whisper 20240930, espnet 202511, speechbrain 1.0.3, lightgbm 4.6.0, scikit-learn 1.6.1; Zonos v0.1 for the speaker embedding.
\item[Hardware:] one NVIDIA RTX 6000 Ada GPU; CPU times on shared nodes with AMD EPYC 7763 processors.
\end{description}}
  \begin{table}[!t]
\caption{Main symbols and terms of Section~\ref{sec:methods}.}
\label{tab:notation}
\centering
\footnotesize
\renewcommand{\arraystretch}{1.08}
\begin{tabular}{@{}
  >{\raggedright\arraybackslash}p{1.75cm}
  >{\raggedright\arraybackslash}p{5.3cm}@{}}
\toprule
\textbf{Symbol} & \textbf{Meaning} \\
\midrule
$x$ & the recording of one utterance, the sender's input \\
$x_k$, $K$ & variant $k$ of the recording; the number of variants \\
$w_k$ & the mixing weight of variant $k$ (Eq.~\eqref{eq:methods:oa}) \\
$A$ & the recognizer \\
$h_k$ & the transcript of variant $k$ \\
$u_{k,i}$ & the $i$-th token of $h_k$: a word, a piece of a word, or the end-of-transcript token \\
$c_k$ & the utterance confidence of $h_k$, the mean log-probability of its tokens (Eq.~\eqref{eq:methods:confidence}) \\
$\omega_k$ & the vote weight of $h_k$ \\
slot $t$, $T$ & a position of the confusion network; the number of slots \\
candidate $a$, $\varepsilon$ & what a transcript proposes for a slot: a word, or the empty word $\varepsilon$ \\
$\mathcal{C}_t$ & the candidates of slot $t$ (Eq.~\eqref{eq:methods:candidates}) \\
$s_t(a)$ & the vote share of $a$ in slot $t$ (Eq.~\eqref{eq:methods:share}) \\
contested slot & a slot with more than one candidate \\
$\ell_k(a)$ & the forced score: how well the audio of $x_k$ supports $a$ (Eq.~\eqref{eq:methods:forced}) \\
$\phi_t(a)$, $D$, $f$ & the features of candidate $a$ (Eq.~\eqref{eq:methods:features}); their number; the selector's scoring function \\
$\sigma_t(a)$ & the score of candidate $a$ in slot $t$, $f(\phi_t(a))$ (Eq.~\eqref{eq:methods:score}) \\
$y_t(a)$, $\mathcal{D}$ & the label of candidate $a$, $1$ if $a$ is the correct candidate of its slot and $0$ otherwise; the training set (Eq.~\eqref{eq:methods:trainset}) \\
$r$, $\rho_t$ & the reference transcript, which the sender never sees, and the reference word aligned with slot $t$
($\varepsilon$ if none); used to fit the selector \\
$\hat y$ & the transmitted transcript \\
\bottomrule
\end{tabular}
\end{table}

  \begin{table*}[!t]
\caption{%
The $32$ features of the selector for one candidate of one contested slot, by group.
The utterance-confidence and acoustic-support groups use the three variants whose vote weight is set by the utterance confidence: the unenhanced recording, MTL-Mimic, and TF-GridNet+OA 0.5.
A missing forced score is replaced by the median of the fitting partition.}
\label{tab:s-features}
\centering
\footnotesize
\begin{tabular}{@{}p{3.3cm}p{13.8cm}@{}}
\toprule
\textbf{Group} & \textbf{Features} \\
\midrule
Votes & vote share of the candidate; number of transcripts that propose the candidate; whether the candidate is the empty word; length of the candidate in characters; whether the candidate is the choice of the vote; number of candidates in the slot; vote share of the empty word in the slot \\
\addlinespace[0.3em]
Variant identity & for each of the five variants, whether its transcript proposes the candidate (five features); number of the transcripts of TF-GridNet+OA 0.25 and 0.75 that contain the candidate at any position \\
\addlinespace[0.3em]
Utterance confidence & highest and lowest confidence among the transcripts that propose the candidate (two features); confidence of each of the three transcripts (three features); no-speech probability of each of the three transcripts (three features); normalized word edit distance between each pair of the three transcripts (three features); mean length of the three transcripts in words \\
\addlinespace[0.3em]
Word-level acoustic support & forced score of the candidate under the audio of each of the three variants (three features); forced score of the candidate under the audio of the variants whose transcripts propose it; lowest of the three forced scores; difference between the highest and the lowest of the three forced scores \\
\addlinespace[0.3em]
Location & relative location of the slot in the confusion network \\
\bottomrule
\end{tabular}
\end{table*}

\subsection{All Compared Systems}
\label{app:systems}
Table~\ref{tab:s-systems} supports Section~\ref{sec:results:main}.
Its lower block adds three compared systems to those of Table~\ref{tab:systems}.
ROVER over the greedy decodes with confidence weights adds a tuned weight on the confidence of the supporting transcripts, in the style of Kumar et al.~\cite{kumar2014fusion}.
The highest-confidence transcript is the greedy decode of the variant with the highest utterance confidence.
The learned transcript switch picks one of the five greedy decodes per recording; the utterance-level router instead chooses among the greedy decodes of the unenhanced, MTL-Mimic, and TF-GridNet+OA 0.5 variants, their vote, and the codec routes.
The block also holds the earlier two-recognizer router described at the end of this section.
We implement Conf-OA of Li et al.~\cite{li2026oa} with its published rule; it has no tuned parameter.
The recognizer decodes the recording and the TF-GridNet output, recovered from the stored TF-GridNet+OA 0.5 file and the recording. The weight of the recording, $1-w$ in Equation~\eqref{eq:methods:oa}, is its confidence as Li et al.~\cite{li2026oa} define it for Whisper (the exponential of a decoded segment's mean token log-probability, averaged over the segments in proportion to their numbers of tokens), divided by the sum of the two confidences, and the recognizer decodes the mixture, with one weight for the whole recording.
Our implementation differs from the original in its models and data: the recognizer is Whisper-base instead of Whisper-large, Parakeet, or Wav2Vec2; the enhancer is TF-GridNet instead of MP-SENet or Demucs~\cite{li2026oa}; and the recordings are those of this study.
SWORD uses the same TF-GridNet and, for one variant, MTL-Mimic.

With one recognizer, SWORD reaches the accuracy of an earlier two-recognizer router.
That router transmits one Whisper-base transcript of a single variant or a codec waveform, and it runs a second, larger Whisper model at the sender only to inform that choice.
On In-domain A, SWORD is $0.2$ points below it, not significant;
on In-domain B, $1.0$ points below, significant (Table~\ref{tab:s-systems}).
\PlannedFloat{table*}{tables/tab_s_systems}{tab:s-systems}

\subsection{Comparison with iROVER}
\label{app:irover}
\OneLineLonger%
Table~\ref{tab:s-irover} supports Section~\ref{sec:results:mechanism}. iROVER (adapted) follows the method of Hillard et al.~\cite{hillard2007irover} in its decision, its training targets, its type of classifier, and its choice of the number of iterations; its systems are the variants of one recognizer, and its features are computed from what Whisper provides. It works on SWORD's confusion network of the five
beam decodes and, as in iROVER, decides only the slots where the transcripts disagree; the other slots keep their only
candidate. In each contested slot, a classifier chooses which system supplies the word: one class for each of the five variants,
which take the place of iROVER's recognizers, and a null class that outputs no word. As in iROVER, the confusion network is aligned to the reference words, with the alignment used for SWORD's labels
(Section~\ref{sec:methods:selector}), and the training target of a slot is the set of variants whose entry matches the reference
word aligned with the slot, or the null class if no variant matches it. Every contested slot of the fitting partition is used for
training, including those without a correct candidate, whose target is the null class ($14.5\%$ of the slots).

The classifier is AdaBoost.MH over decision stumps, the algorithm of BoosTexter that iROVER used, in its open-source
reimplementation icsiboost with the default settings, its own handling of missing values, and the set of matching variants as a
multi-label target. iROVER used the logistic loss of BoosTexter; icsiboost offers only the exponential loss. As in iROVER, the
number of iterations is chosen by ten-fold cross-validation on the training data: we split the fitting partition by utterance
into ten parts and chose, from $1$ to $1{,}000$, the number with the lowest classification error averaged over the ten held-out
parts, where a slot counts as an error if its highest-scoring class is not in its target set; this number is $766$. The final
model is trained on the whole fitting partition with $766$ iterations; the selection set is not used. All features are used;
in iROVER, adding all features gave the lowest development WER.

The $85$ features of a slot follow iROVER's feature classes. For each variant, they are whether it is present in the recording, the number of other variants with the same entry, whether its entry matches the entry of
each other variant, its character length and whether it is the empty word, its vote share, and whether it is ROVER's choice; as
its word confidence, its forced score under its own audio and its posterior in its own N-best list; and, in place of iROVER's
cross-system confidences, the forced scores of its word under the audio of the other main variants. For each pair of variants,
they include the character edit distance between their entries, and for the slot, the number of candidates and the entropy of
the vote shares. They also include each variant's utterance confidence and no-speech probability, the vote share of the empty
word, the relative position of the slot, and the number of variants present; iROVER does not use these features. iROVER's features from
lattices and frame-wise posteriors, its separate acoustic and language-model scores, and minimum frame-error features have no
counterpart in Whisper and are left out; its word durations and its lists of frequently misrecognized words, which it collects on
development data, are also left out. Forced scores exist for
the three main variants only.

On the contested slots with a label, iROVER (adapted) keeps the correct candidate in $73.0\%$ to $78.8\%$ of the slots of the test
sets, SWORD in $77.4\%$ to $82.0\%$, and ROVER over the beam decodes in $72.9\%$ to $80.0\%$. In the Clean and Good bands, SWORD and
iROVER (adapted) are within $0.13$ points on every set, and SWORD's advantage is largest in the Severe bands, $0.46$ to $1.58$ points.
In no band of the four sets is SWORD significantly worse than iROVER (adapted).
Against ROVER over the beam decodes, iROVER (adapted) is significantly lower on both draws of the speaker-disjoint set and not significantly different on the other three sets (Table~\ref{tab:s-irover}).
  \begin{table*}[!t]
\caption{%
WER of iROVER (adapted), SWORD, ROVER over the beam decodes, and beam search at Whisper-base, and the paired differences between iROVER (adapted) and each of the other three, with $95\%$ intervals. Speaker-disjoint: first and second noise draw.
One bound, $-0.002$, is printed with three decimals because it rounds to zero.}
\label{tab:s-irover}
\centering
\footnotesize
\setlength{\tabcolsep}{4pt}
\begin{tabular}{@{}>{\raggedright\arraybackslash}p{3.1cm} c c c c c@{}}
\toprule
 & \begin{tabular}[b]{@{}c@{}}\textbf{In-domain}\\ \textbf{A}\end{tabular} & \begin{tabular}[b]{@{}c@{}}\textbf{In-domain}\\ \textbf{B}\end{tabular} & \begin{tabular}[b]{@{}c@{}}\textbf{Speaker-disjoint,}\\ \textbf{first draw}\end{tabular} & \begin{tabular}[b]{@{}c@{}}\textbf{Speaker-disjoint,}\\ \textbf{second draw}\end{tabular} & \begin{tabular}[b]{@{}c@{}}\textbf{External}\\ \textbf{noise set}\end{tabular} \\
\midrule
\multicolumn{6}{@{}l}{\emph{WER (\%)}} \\
iROVER (adapted) & $12.78$ & $13.23$ & $24.27$ & $24.21$ & $14.96$ \\
SWORD & $12.41$ & $12.79$ & $23.73$ & $23.80$ & $14.53$ \\
ROVER (beam decodes) & $12.74$ & $13.23$ & $24.63$ & $24.98$ & $14.42$ \\
Beam search & $14.20$ & $15.19$ & $27.56$ & $27.35$ & $18.54$ \\
\addlinespace
\multicolumn{6}{@{}l}{\emph{Paired difference in points, with its $95\%$ interval}} \\
SWORD minus iROVER (adapted) & $-0.37$ [$-0.56$, $-0.20$] & $-0.44$ [$-0.63$, $-0.24$] & $-0.53$ [$-0.78$, $-0.31$] & $-0.41$ [$-0.68$, $-0.16$] & $-0.43$ [$-0.72$, $-0.08$] \\
iROVER (adapted) minus ROVER (beam decodes) & $+0.04$ [$-0.17$, $+0.27$] & $-0.00$ [$-0.27$, $+0.26$] & $-0.36$ [$-0.73$, $-0.002$] & $-0.78$ [$-1.58$, $-0.12$] & $+0.54$ [$-0.12$, $+1.02$] \\
iROVER (adapted) minus beam search & $-1.41$ [$-1.91$, $-0.91$] & $-1.96$ [$-3.02$, $-1.19$] & $-3.30$ [$-3.97$, $-2.66$] & $-3.14$ [$-4.02$, $-2.44$] & $-3.58$ [$-4.74$, $-2.73$] \\
\bottomrule
\end{tabular}
\end{table*}

\subsection{Audio-Quality Bands, Generalization Tables, and Clipped WER}
\label{app:generalization}
Tables~\ref{tab:s-bands-wer} to~\ref{tab:s-bands-usable} support Section~\ref{sec:results:bands}.
On the external noise set, the usable shares are given without intervals.
Against greedy decoding, beam search, Conf-OA, ROVER over the beam decodes, and the N-best reranker over the five variants, SWORD is significantly lower in $76$ of the $121$ band comparisons of the four sets, not significantly different in $45$, and significantly higher in none.
The $88$ conditions of Section~\ref{sec:results:bands} count both noise draws of the speaker-disjoint set, and two of the $11$ are one condition under the two draws.
Table~\ref{tab:s-payload} supports Section~\ref{sec:results:payload}.
\PlannedFloat{table*}{tables/tab_s_bands_wer}{tab:s-bands-wer}
\PlannedFloat{table*}{tables/tab_s_bands_paired}{tab:s-bands-paired}
\PlannedFloat{table*}{tables/tab_s_bands_usable}{tab:s-bands-usable}
\PlannedFloat{table*}{tables/tab_s_payload}{tab:s-payload}

Table~\ref{tab:s-generalization} supports Section~\ref{sec:results:generalization}.
The comparison that tested the choice of SWORD's configuration uses the first noise draw.
On the second noise draw of the same utterances, SWORD is $0.87$ points below SWORD (greedy decodes, N-best list) ($[-1.15, -0.59]$).

A sensitivity analysis clips the error of each recording at $100\%$ before averaging,
which limits the weight of recordings in which a decode repeats a phrase.
Every comparison of Table~\ref{tab:main} stays significant or not significant, with one exception.
On the external noise set, the difference between SWORD and ROVER over the beam decodes is $+0.1$ points and not significant;
clipped, it is $+0.32$ points ($[+0.04, +0.67]$) and significant, so ROVER over the beam decodes then has the lower WER.
On In-domain A, the difference between SWORD and the N-best reranker over the five variants stays not significant ($-0.1$ points, $[-0.4, +0.2]$).
The comparison that tested the choice, SWORD against SWORD (greedy decodes, N-best list), is $-0.97$ points ($[-1.23, -0.70]$) when clipped.
Beam search with Whisper's temperature fallback, which is not a row of Table~\ref{tab:main}, has a WER of $15.7\%$ on In-domain A and $16.4\%$ on In-domain B.
SWORD is $3.3$ and $3.6$ points below it, both significant.
This beam search is not significantly different from greedy decoding and is above the one of that table, significantly on In-domain A only.
  \begin{table*}[!t]
\caption{%
Paired difference SWORD minus system in points with its $95\%$ interval, with Whisper-base, on the speaker-disjoint set (first and second noise draw) and on the external noise set.
The last two rows hold paired differences against Conf-OA; a dash marks a system that was not run on that set.}
\label{tab:s-generalization}
\centering
\scriptsize
\begin{tabular}{@{}l c c c@{}}
\toprule
\textbf{SWORD minus system} & \textbf{Speaker-disjoint} & \textbf{Speaker-disjoint, second draw} & \textbf{External} \\
\midrule
Greedy decoding & $-7.69$ [$-8.65$, $-6.76$] & $-7.96$ [$-9.12$, $-7.00$] & $-6.44$ [$-7.85$, $-5.19$] \\
Best single variant (greedy decoding) & $-7.13$ [$-8.20$, $-6.13$] & $-6.61$ [$-7.41$, $-5.83$] & $-2.08$ [$-2.87$, $-1.38$] \\
Beam search & $-3.83$ [$-4.44$, $-3.24$] & $-3.55$ [$-4.34$, $-2.90$] & $-4.01$ [$-5.00$, $-3.19$] \\
Best single variant (beam search) & $-3.00$ [$-3.64$, $-2.40$] & $-2.87$ [$-3.39$, $-2.40$] & $-1.21$ [$-1.89$, $-0.70$] \\
Conf-OA & $-6.22$ [$-7.12$, $-5.30$] & $-5.79$ [$-6.53$, $-5.12$] & {--} \\
\addlinespace
ROVER (greedy decodes) & $-3.67$ [$-4.26$, $-3.10$] & $-3.60$ [$-4.13$, $-3.06$] & $-1.10$ [$-1.74$, $-0.53$] \\
ROVER (beam decodes) & $-0.89$ [$-1.19$, $-0.62$] & $-1.19$ [$-1.85$, $-0.63$] & $+0.11$ [$-0.26$, $+0.44$] \\
\addlinespace
N-best reranker (two variants) & $-2.06$ [$-2.59$, $-1.56$] & $-1.53$ [$-1.93$, $-1.08$] & $-0.66$ [$-1.12$, $-0.28$] \\
N-best reranker (five variants) & $-1.25$ [$-1.80$, $-0.74$] & $-1.08$ [$-1.52$, $-0.68$] & $-0.19$ [$-0.60$, $+0.18$] \\
\addlinespace
SWORD (greedy decodes) & $-1.97$ [$-2.39$, $-1.55$] & $-2.04$ [$-2.41$, $-1.69$] & $-1.00$ [$-1.51$, $-0.50$] \\
SWORD (greedy decodes, N-best list) & $-0.94$ [$-1.21$, $-0.66$] & $-0.87$ [$-1.15$, $-0.59$] & $-0.70$ [$-1.06$, $-0.37$] \\
\midrule
ROVER (greedy decodes) minus Conf-OA & $-2.55$ [$-3.18$, $-1.99$] & $-2.19$ [$-2.61$, $-1.79$] & {--} \\
SWORD (greedy decodes) minus Conf-OA & $-4.25$ [$-5.03$, $-3.48$] & $-3.75$ [$-4.42$, $-3.20$] & {--} \\
\bottomrule
\end{tabular}
\end{table*}

\subsection{Single Variants and Fusion}
\label{app:variants}
\OneLineShorter%
Table~\ref{tab:s-variants} supports Section~\ref{sec:results:diversity}.
The best single variant of a recognizer size and decoding method is the variant with the lowest WER on the selection set.
At Whisper-base, it is TF-GridNet+OA 0.5 with greedy decoding and TF-GridNet+OA 0.25 with beam search; the choice used the recordings of the selection set of at most $30$~s, for which all five variants are available.
On In-domain A and In-domain B, the rows of TF-GridNet+OA 0.25 and 0.75 and the comparisons whose best single variant is one of these two (greedy decoding at Whisper-tiny and Whisper-small, beam search at Whisper-base) cover the recordings of at most $30$~s.
Block (b) holds $77$ comparisons of a fused system with the best single variant at Whisper-tiny, Whisper-base, and Whisper-small;
in $76$ of them the fused system is significantly lower, among them all $14$ on the two noise draws of the speaker-disjoint set.
The exception is SWORD (greedy decodes, N-best list) at Whisper-small on the external noise set ($-0.64$ points, $[-1.32, +0.06]$).
MTL-Mimic alone is above the unenhanced recording in all $14$ comparisons of block (a).
A single TF-GridNet variant lowers the WER significantly in three groups of comparisons.
On the second noise draw of the speaker-disjoint set, TF-GridNet+OA 0.5 and TF-GridNet+OA 0.25 alone lower the WER of Whisper-base by $1.3$ and $1.6$ points, both significant.
At Whisper-tiny on In-domain A, the same two variants lower it by $1.8$ and $1.7$ points, both significant.
On the external noise set, all three single TF-GridNet variants lower the WER significantly at Whisper-tiny, Whisper-base, and Whisper-small (not tabulated); at Whisper-base, the three of them lower it by $3.3$ to $4.4$ points, all significant.

With greedy decoding on both sides, on In-domain A, ROVER over the greedy decodes and SWORD (greedy decodes) are $1.7$ and $2.7$ points below the best single variant, both significant.
With greedy decoding at Whisper-base, TF-GridNet+OA 0.5 is $0.2$ points below the unenhanced recording on In-domain A and $0.6$ points on In-domain B (against the earlier decode of Section~\ref{app:disclosures}), neither significant,
and MTL-Mimic is $4.7$ points above it on In-domain A.
\PlannedFloat{table*}{tables/tab_s_variants}{tab:s-variants}

\subsection{Error-Type Counts and Pooled WER}
\label{app:errors-cost}
\OneLineShorter%
Table~\ref{tab:s-errors} supports Section~\ref{sec:results:diversity}.
Over all conditions of In-domain A, greedy decoding inserts $1{,}289$ words, ROVER over the greedy decodes $885$, SWORD (greedy decodes), which replaces only the vote with the selector, $496$, and SWORD $381$.
Under the speech interferer at $0$~dB on In-domain A, ROVER over the greedy decodes inserts $310$ words and SWORD $75$.
The four systems are in the same order of inserted words on In-domain B and the speaker-disjoint set.
Each transcript is aligned with its reference after text normalization, and the counts are summed over all recordings of a set.
The pooled WER, all errors of a set divided by all its reference words, is $15.0\%$ for greedy decoding, $13.3\%$ for beam search, and $11.7\%$ for SWORD on In-domain A,
and $15.1\%$, $13.4\%$, and $11.4\%$ on In-domain B;
the order of these systems is that of Table~\ref{tab:main}.
\PlannedFloat{table*}{tables/tab_s_errors}{tab:s-errors}

\subsection{Recognizer Sizes}
\label{app:sizes}
Table~\ref{tab:s-sizes-bands} supports Section~\ref{sec:results:size} with the comparisons by band.
At Whisper-tiny, every difference in a Severe band is significant.
Over all conditions, SWORD is significantly below ROVER over the beam decodes on In-domain A and In-domain B at Whisper-tiny and on In-domain A at Whisper-small. On In-domain A at Whisper-small, in the Clean band, ROVER over the beam decodes is significantly lower, by $0.2$ points.
At Whisper-small on the external noise set, SWORD is $4.6$ points below greedy decoding and $3.3$ points below beam search in the Severe band, both significant.
At Whisper-large-v3-turbo, no band interval of SWORD against greedy decoding or beam search is above zero. Of the five other systems that combine variants at that size, two have a band interval above zero, both against beam search in the Severe band under the speech interferer: ROVER over the greedy decodes on In-domain B and ROVER over the beam decodes on the speaker-disjoint set.
At this size, SWORD (greedy decodes, N-best list), the configuration SWORD replaced, has a lower WER on In-domain B, $5.0\%$ against $5.1\%$ (not tested).
In our implementation, which differs from the original in its models and data (Section~\ref{app:systems}), Conf-OA does not lower the WER at this size: it is above greedy decoding on all three sets, significantly on the speaker-disjoint set, by $0.7$ points.
\PlannedFloat{table*}{tables/tab_s_sizes_bands}{tab:s-sizes-bands}

\subsection{Ablations and Controls}
\label{app:ablations}
Table~\ref{tab:s-ablations} reports the ablations. Its first block removes the three TF-GridNet variants from SWORD and fits the selector again; its second block changes SWORD (greedy decodes), the configuration on which these ablations were run.
SWORD without TF-GridNet, which keeps the unenhanced and MTL-Mimic variants, is $1.1$, $1.4$, and $3.3$ points above SWORD on In-domain A, In-domain B, and the external noise set, all significant.
SWORD without TF-GridNet, whose only enhanced variant raises the WER alone, is still $0.6$, $1.0$, and $0.7$ points below beam search on the three sets, all significant.
On In-domain A, SWORD (greedy decodes) with two variants, the unenhanced recording and TF-GridNet+OA 0.5, is $0.6$ points above the five-variant system, significant,
and SWORD (greedy decodes) with MTL-Mimic as a third variant is $0.1$ points above it, also significant.
The N-best reranker over the five variants receives the full N-best lists of the same five beam searches and picks one of their transcripts; it uses the features of the N-best reranker over two variants and was fitted on the fitting partition.

\OneLineLonger%
Keeping in every slot the candidate of the path closest to the reference (Section~\ref{app:reproducibility}) gives the lowest
WER that any selector can reach on a network.
On the network of SWORD (greedy decodes), this bound is $9.7\%$ on In-domain A and $10.4\%$ on In-domain B.
ROVER over the greedy decodes reaches $14.2\%$ and $15.0\%$
and SWORD (greedy decodes) $13.2\%$ and $14.1\%$ (Table~\ref{tab:s-systems}).
  \begin{table*}[!t]
\caption{%
Ablations with Whisper-base: paired WER differences in points with their $95\%$ intervals; a dash marks a set on which the row was not run.
Three variants: the unenhanced recording, MTL-Mimic, and TF-GridNet+OA 0.5; two variants: the unenhanced recording and TF-GridNet+OA 0.5.
OA: observation adding with the stated mixing weight.}
\label{tab:s-ablations}
\centering
\scriptsize
\begin{tabular}{@{}l ccc@{}}
\toprule
\textbf{Comparison} & \textbf{In-domain A} & \textbf{In-domain B} & \textbf{External} \\
\midrule
\multicolumn{4}{@{}l}{\emph{Changed system minus SWORD}} \\
SWORD without TF-GridNet & $+1.14$ [$+0.79$, $+1.47$] & $+1.40$ [$+1.05$, $+1.75$] & $+3.33$ [$+2.71$, $+3.93$] \\
\addlinespace
\multicolumn{4}{@{}l}{\emph{Changed system minus SWORD (greedy decodes)}} \\
SWORD (greedy decodes), vote features only & $+0.87$ [$+0.62$, $+1.14$] & $+0.78$ [$+0.46$, $+1.12$] & {--} \\
SWORD (greedy decodes) without the forced scores & $+0.33$ [$+0.17$, $+0.49$] & $+0.28$ [$+0.15$, $+0.42$] & {--} \\
SWORD (greedy decodes) without the variant-identity features & $+0.06$ [$-0.03$, $+0.17$] & $+0.00$ [$-0.07$, $+0.07$] & {--} \\
SWORD (greedy decodes) with three variants & $+0.13$ [$+0.01$, $+0.26$] & $+0.14$ [$-0.02$, $+0.31$] & {--} \\
SWORD (greedy decodes) with three variants, without the forced scores & $+0.44$ [$+0.29$, $+0.59$] & $+0.45$ [$+0.24$, $+0.64$] & {--} \\
SWORD (greedy decodes) with two variants & $+0.65$ [$+0.41$, $+0.90$] & $+0.84$ [$+0.48$, $+1.23$] & {--} \\
\bottomrule
\end{tabular}
\end{table*}

\subsection{Sender Cost}
\label{app:cost}
Table~\ref{tab:s-cost} reports the full cost measurements behind Table~\ref{tab:cost}.
Each sender runs only its own components; the speaker encoder and the receiver are excluded.
The operation counts are computed for a reference utterance of $7.14$~s, the mean utterance length used for the cost measurements.
The CPU nodes were shared, so the CPU times are upper estimates.
  \begin{table*}[!t]
\caption{%
Sender cost of the Whisper-base senders that enhance the recording (upper block) and of systems that transmit one decode (lower block).
Operations are multiply-accumulate operations per second of audio, in units of $10^{9}$ (GMACs).
Memory is the peak resident memory of the sender process in mebibytes (MiB); times are medians per recording.
The row with integer weights stores the recognizer weights as 8-bit integers; a dash marks a cell that was not measured.}
\label{tab:s-cost}
\centering
\scriptsize
\begin{tabular}{@{}l ccccc@{}}
\toprule
 & Operations & Memory & \multicolumn{3}{c}{Time per recording (s)} \\
\cmidrule(l){4-6}
\textbf{System} & (GMACs) & (MiB) & One CPU thread & Four CPU threads & One GPU \\
\midrule
SWORD & $415.9$ & $1{,}617$ & $98.18$ & $35.59$ & $1.44$ \\
iROVER (adapted) & $415.9$ & $1{,}578$ & $99.93$ & $35.85$ & $1.44$ \\
SWORD (greedy decodes, N-best list) & $402.6$ & $1{,}549$ & $77.74$ & $30.49$ & $1.54$ \\
SWORD (greedy decodes) & $398.2$ & $1{,}596$ & $73.18$ & $37.14$ & $1.37$ \\
N-best reranker (two variants) & $391.6$ & $1{,}585$ & $74.11$ & $32.41$ & $1.01$ \\
ROVER (greedy decodes) & $390.1$ & $1{,}538$ & $79.88$ & $28.39$ & $1.37$ \\
Conf-OA & $361.2$ & $1{,}269$ & $79.84$ & $27.75$ & $0.67$ \\
\addlinespace
Greedy decoding (Whisper-base) & $7.0$ & $1{,}009$ & $1.84$ & $1.05$ & $0.13$ \\
Beam search (Whisper-base) & $10.6$ & $1{,}029$ & $3.70$ & $1.89$ & $0.15$ \\
Greedy decoding (Whisper-small) & $27.8$ & $1{,}986$ & $6.05$ & $2.69$ & $0.22$ \\
Greedy decoding (Whisper-small), integer weights & $27.8$ & $1{,}395$ & $4.30$ & $1.65$ & {--} \\
Greedy decoding (Whisper-large-v3-turbo) & $162.8$ & $5{,}240$ & $29.25$ & $10.57$ & $0.11$ \\
\bottomrule
\end{tabular}
\end{table*}

\subsection{Notes on the Evaluation Protocol}
\label{app:disclosures}
To avoid choosing SWORD's configuration on the same data we report, we kept one set untouched: we chose the configuration on the two in-domain sets and the external noise set, and then tested it once, on the speaker-disjoint set, against the configuration it replaced; it was lower by $0.94$ points (Section~\ref{sec:results:generalization}).
Only systems that use greedy decodes had been run on that set before the test.

The main comparisons (Section~\ref{sec:methods:evaluation}) are those declared up to the confirmation test.
We ran no size between Whisper-small and Whisper-large-v3-turbo.

The fitting partition, the selection set, and the two in-domain sets are split by source utterance.
They are drawn from the same speakers and share most of their noise signals;
the external noise set shares these speakers, and only the speaker-disjoint set has new ones.
We ran the utterance-level router and the codec routes on the two in-domain sets only, and Conf-OA also on the speaker-disjoint set.

Greedy decoding uses Whisper's unseeded temperature fallback, so two runs of a system that uses greedy decodes can differ;
differences from such a system below about $0.3$ WER points are within that variation.
Apart from the exceptions below, all systems of one recognizer are compared on the same decodes.
At Whisper-base on In-domain A and In-domain B, the row of greedy decoding is the greedy decode of the stored $16$-bit unenhanced recording, as on the other sets.
An earlier decode of the signal in memory gave $16.2\%$ and $17.4\%$.
For the recordings of at most $30$~s, the systems that fuse greedy decodes at Whisper-base and the single-variant comparisons keep the transcripts of that earlier run on these two sets, so they do not read the stored file for those recordings. Part of the forced scores of SWORD (greedy decodes) is filled with the median.
We measured the cost of SWORD at Whisper-base only.
The study does not compare SWORD with methods that change the recognizer or add a language model, such as fine-tuning on noisy speech.

The experiment at Whisper-large-v3-turbo fixed its systems, sets, and the comparisons of SWORD against greedy decoding, beam search, and ROVER over the beam decodes before any of its results were computed. We fitted its selector with the settings of Section~\ref{sec:setup:instantiation} on the Whisper-large-v3-turbo decodes of the fitting partition.
On the speaker-disjoint set, it uses the first noise draw.
Its beam search is SWORD's beam decode of the unenhanced recording. The earlier beam decode that the other rows of Table~\ref{tab:sizes} use at that size has the same normalized transcript in $8{,}441$ of $8{,}445$ recordings.
At this size, SWORD's decodes and forced scores take $1.2$~s per recording, against $0.16$~s for beam search;
these times are medians over the decoding runs, not measured as in Table~\ref{tab:s-cost}.

The recordings are stored as $16$-bit files, so a mixture that exceeds full scale is clipped.
This concerns $1.4\%$ to $1.8\%$ of the recordings with added noise of the in-domain and speaker-disjoint sets, at most $0.0003\%$ of their samples,
and $5.1\%$ to $6.7\%$ of the recordings at \mbox{$0$~dB} with the speech interferer.
All systems read the same files, apart from the transcripts kept from the decode of the signal in memory (above); the external benchmark files do not exceed full scale.
This measurement recomputed the noisy mixtures with this study's mixing code and seeds; on the fitting partition and the selection set, $1.6\%$ and $1.9\%$ of them exceed full scale.
The enhanced variants, from which the other observation-adding mixtures and the input of Conf-OA are rebuilt, are also stored as $16$-bit files.
On In-domain A, In-domain B, and the speaker-disjoint set, the stored MTL-Mimic output reaches full scale in $25$ to $37$ recordings,
and the stored TF-GridNet+OA 0.5 file in $4$ to $16$.
Every reported number follows the implementation rules of Section~\ref{app:reproducibility}; the rule for the last MTL-Mimic chunk concerns $65$ recordings of In-domain A and the fitting partition.


\end{document}